\pdfoutput=1
\RequirePackage{fix-cm}
\documentclass[journal]{IEEEtran}

\usepackage{cite}
\usepackage{amsmath,amssymb,amsfonts}
\usepackage{array}
\usepackage{booktabs}
\usepackage{multirow}
\usepackage{graphicx}
\usepackage{microtype}
\usepackage[caption=false,font=footnotesize]{subfig}
\usepackage{textcomp}
\usepackage{xcolor}
\usepackage[hyphens]{url}
\usepackage[hidelinks]{hyperref}
\usepackage[acronym]{glossaries}
\glsdisablehyper
\usepackage{cleveref}
\crefname{figure}{Fig.}{Figs.}
\Crefname{figure}{Fig.}{Figs.}
\crefname{equation}{Eq.}{Eqs.}
\Crefname{equation}{Eq.}{Eqs.}
\crefname{table}{Table}{Tables}
\Crefname{table}{Table}{Tables}
\crefname{section}{Section}{Sections}
\Crefname{section}{Section}{Sections}
\usepackage{siunitx}
\usepackage{xspace}
\DeclareMathSizes{8}{8}{7.2}{7.2}
\DeclareMathSizes{10}{10}{7.2}{7.2}

\DeclareSIUnit[quantity-product = ]\percent{\%}

\graphicspath{{figures/}}
\newcommand{\PaperTitle}{%
  Chiral: A 3.5-Bit Mirrored-Coset Format and Microarchitecture for Low-Bit LLM Inference%
}

\newcommand{\PaperAuthors}{%
  \author{Yunxiang~He$^{*}$, Quanyu~Chen$^{*}$, and Xin~Lou%
  \thanks{$^{*}$Yunxiang~He and Quanyu~Chen contributed equally to this work.}%
  \thanks{The authors are with the School of Information Science and Technology, ShanghaiTech University, Shanghai 201210, China (\mbox{e-mail:} \{heyx2025, chenqy2026, louxin\}@shanghaitech.edu.cn). Corresponding author: Xin~Lou.}%
  }%
}

\hypersetup{
  pdftitle={\PaperTitle},
  pdfauthor={Yunxiang He, Quanyu Chen, and Xin Lou}
}
\newcommand{\Chiral}{Chiral\xspace}
\newcommand{\ChiralTwo}{Chiral-2.5\xspace}
\newcommand{\ChiralThree}{Chiral-3.5\xspace}
\newcommand{\ChiralFour}{Chiral-4.5\xspace}
\newcommand{\MXFP}{\textup{MXFP4}\xspace}
\newcommand{\NVFP}{\textup{NVFP4}\xspace}
\newcommand{\IQS}{\textup{IQ3-S}\xspace}
\newcommand{\QThreeK}{\textup{Q3-K}\xspace}
\newcommand{\AMSSym}{\textup{AMS-SYM}\xspace}
\newcommand{\AMSSymE}{\textup{AMS-SYM (E2M1)}\xspace}
\newcommand{\AMSSymI}{\textup{AMS-SYM (Int)}\xspace}
\newcommand{\BF}{\textup{BF16}\xspace}

\newcommand{\bpw}{\textup{bpw}\xspace}
\newcommand{\Hrot}{\mathbf{H}_{128}}

\newacronym{llm}{LLM}{large language model}
\newacronym{gpu}{GPU}{graphics processing unit}
\newacronym{npu}{NPU}{neural processing unit}
\newacronym{asic}{ASIC}{application-specific integrated circuit}
\newacronym{rtl}{RTL}{register-transfer level}
\newacronym{eda}{EDA}{electronic design automation}
\newacronym{ppa}{PPA}{power, performance, and area}
\newacronym{sta}{STA}{static timing analysis}
\newacronym{vcd}{VCD}{value change dump}
\newacronym{sdf}{SDF}{standard delay format}
\newacronym{lut}{LUT}{lookup table}
\newacronym{mac}{MAC}{multiply--accumulate}
\newacronym{csa}{CSA}{carry-save adder}
\newacronym{lzc}{LZC}{leading-zero counter}
\newacronym{rne}{RNE}{round-to-nearest-even}
\newacronym{simt}{SIMT}{single-instruction multiple-thread}
\newacronym{sm}{SM}{streaming multiprocessor}
\newacronym{cta}{CTA}{cooperative thread array}
\newacronym{ptx}{PTX}{parallel thread execution}
\newacronym{sass}{SASS}{streaming assembler}
\newacronym{gqa}{GQA}{grouped-query attention}
\newacronym{kv}{KV}{key--value}
\newacronym{ppl}{PPL}{perplexity}
\newacronym{ptq}{PTQ}{post-training quantization}
\newacronym{sram}{SRAM}{static random-access memory}
\newacronym{dram}{DRAM}{dynamic random-access memory}
\newacronym{hbm}{HBM}{high-bandwidth memory}
\newacronym{edp}{EDP}{energy--delay product}
\newacronym{mse}{MSE}{mean squared error}
\newacronym{ci}{CI}{confidence interval}
\newacronym{pp}{pp}{percentage points}
\newacronym{svt}{SVT}{standard threshold voltage}

\newcommand{\MetricChiralBpw}{3.50}
\newcommand{\MetricChiralTwoBpw}{2.50}
\newcommand{\MetricChiralFourBpw}{4.50}

\newcommand{\MetricChiralTableBytes}{32}

\newcommand{\MetricSwiGLUSingleErr}{17.53}
\newcommand{\MetricSwiGLUDualErr}{7.04}

\newcommand{\MetricSwiGLURed}{59.84}
\newcommand{\MetricSwiGLUMseRed}{83.87}
\newcommand{\MetricSiLUSingleErr}{14.38}
\newcommand{\MetricSiLUDualErr}{10.93}
\newcommand{\MetricSiLUHit}{23.48}
\newcommand{\MetricSiLURed}{23.99}

\newcommand{\MetricPPLOneFiveBF}{12.269}
\newcommand{\MetricPPLOneFiveNVFP}{13.255}
\newcommand{\MetricPPLOneFiveChiral}{13.312}
\newcommand{\MetricPPLOneFiveIQS}{13.754}
\newcommand{\MetricPPLOneFiveMXFP}{13.873}
\newcommand{\MetricPPLOneFiveAMS}{14.787}
\newcommand{\MetricPPLOneFiveQThreeK}{14.902}

\newcommand{\MetricPPLSevenBF}{8.964}
\newcommand{\MetricPPLSevenNVFP}{9.301}
\newcommand{\MetricPPLSevenChiral}{9.366}
\newcommand{\MetricPPLSevenIQS}{9.632}
\newcommand{\MetricPPLSevenAMS}{9.855}
\newcommand{\MetricPPLSevenMXFP}{9.958}
\newcommand{\MetricPPLSevenQThreeK}{10.075}
\newcommand{\MetricPPLSevenChiralTwo}{11.512}
\newcommand{\MetricPPLSevenChiralFour}{9.046}

\newcommand{\MetricPPLEightBF}{8.183}
\newcommand{\MetricPPLEightNVFP}{8.711}
\newcommand{\MetricPPLEightChiral}{8.962}
\newcommand{\MetricPPLEightIQS}{9.124}
\newcommand{\MetricPPLEightMXFP}{9.278}
\newcommand{\MetricPPLEightQThreeK}{9.876}
\newcommand{\MetricPPLEightAMS}{9.905}

\newcommand{\MetricPPLFourteenBF}{6.988}
\newcommand{\MetricPPLFourteenNVFP}{7.466}
\newcommand{\MetricPPLFourteenChiral}{7.556}
\newcommand{\MetricPPLFourteenChiralASixteen}{7.553}
\newcommand{\MetricPPLFourteenChiralADelta}{+0.0027}
\newcommand{\MetricPPLFourteenMXFP}{7.803}
\newcommand{\MetricPPLFourteenIQS}{7.853}
\newcommand{\MetricPPLFourteenQThreeK}{8.019}
\newcommand{\MetricPPLFourteenAMS}{8.125}

\newcommand{\MetricZSSevenBF}{71.83}
\newcommand{\MetricZSSevenNVFP}{71.43}
\newcommand{\MetricZSSevenChiral}{71.23}
\newcommand{\MetricZSSevenAMS}{70.86}
\newcommand{\MetricZSSevenMXFP}{70.66}
\newcommand{\MetricZSSevenIQS}{70.49}
\newcommand{\MetricZSSevenQThreeK}{70.06}
\newcommand{\MetricZSSevenChiralTwo}{67.61}
\newcommand{\MetricZSSevenChiralFour}{70.66}

\newcommand{\MetricPPLSevenRotBF}{8.962}
\newcommand{\MetricPPLSevenRotNVFP}{9.423}
\newcommand{\MetricPPLSevenRotChiral}{9.690}
\newcommand{\MetricPPLSevenRotMXFP}{9.599}
\newcommand{\MetricPPLSevenRotAMS}{9.886}
\newcommand{\MetricPPLSevenRotIQS}{9.919}
\newcommand{\MetricPPLSevenRotQThreeK}{9.980}

\newcommand{\MetricZSSevenRotBF}{71.68}
\newcommand{\MetricZSSevenRotChiral}{71.64}
\newcommand{\MetricZSSevenRotMXFP}{71.60}
\newcommand{\MetricZSSevenRotAMS}{70.70}
\newcommand{\MetricZSSevenRotNVFP}{69.94}
\newcommand{\MetricZSSevenRotQThreeK}{69.81}
\newcommand{\MetricZSSevenRotIQS}{69.63}

\newcommand{\MetricZSFourteenBF}{74.88}
\newcommand{\MetricZSFourteenMXFP}{74.96}
\newcommand{\MetricZSFourteenChiral}{74.80}
\newcommand{\MetricZSFourteenQThreeK}{74.69}
\newcommand{\MetricZSFourteenNVFP}{74.59}
\newcommand{\MetricZSFourteenAMS}{74.52}
\newcommand{\MetricZSFourteenIQS}{73.62}
\newcommand{\MetricZSFourteenVsIQS}{+1.18}

\newcommand{\MetricZSEightBF}{72.74}
\newcommand{\MetricZSEightNVFP}{70.67}
\newcommand{\MetricZSEightChiral}{71.32}
\newcommand{\MetricZSEightIQS}{70.33}
\newcommand{\MetricZSEightMXFP}{68.60}
\newcommand{\MetricZSEightQThreeK}{69.25}
\newcommand{\MetricZSEightAMS}{68.21}

\newcommand{\MetricGpuSpeedupBOneLow}{1.90}
\newcommand{\MetricGpuSpeedupBOneHigh}{1.99}

\newcommand{\MetricGpuSevenBFourTps}{599.26}

\newcommand{\MetricGpuVramSaveLow}{0.57}
\newcommand{\MetricGpuVramSaveHigh}{0.81}
\newcommand{\MetricGpuSassBefore}{520}
\newcommand{\MetricGpuSassAfter}{320}

\newcommand{\MetricAreaFiveIQSDec}{2,707}

\newcommand{\MetricAreaFiveSaveVsIQS}{23.6}
\newcommand{\MetricDecSaveVsIQS}{72.4}
\newcommand{\MetricDecRatioIQS}{3.62}
\newcommand{\MetricPwrFiveSaveVsIQS}{16.2}
\newcommand{\MetricPwrGaussianFiveSaveVsIQS}{17.3}
\newcommand{\MetricAreaOneGSaveVsIQS}{22.6}

\newcommand{\MetricPwrOneGSaveVsIQS}{9.0}
\newcommand{\MetricPwrGaussianOneGSaveVsIQS}{10.2}
\newcommand{\MetricSysEngChiralLow}{99.2}
\newcommand{\MetricSysEngChiralHigh}{100.7}
\newcommand{\MetricSysEngChiralComp}{3.55}
\newcommand{\MetricSysEngChiralLeak}{0.014}
\newcommand{\MetricSysEngChiralSramLow}{1.27}
\newcommand{\MetricSysEngChiralSramHigh}{2.81}
\newcommand{\MetricSysEngChiralDramDyn}{82.27}
\newcommand{\MetricSysEngChiralDramBg}{11.85}
\newcommand{\MetricSysEngChiralDram}{94.12}
\newcommand{\MetricSysEngChiralOther}{0.21}

\newcommand{\MetricSysSaveMXFPPct}{16.0}

\newcommand{\MetricSysSaveNVFPPct}{21.1}
\newcommand{\MetricSysTpsHbm}{229.1}
\newcommand{\MetricSysTpsHbmMXFP}{189.4}
\newcommand{\MetricSysTpsHbmNVFP}{179.0}

\newcommand{\MetricSysTpsLpddr}{32.8}

\newcommand{\MetricSysTpsDdr}{16.7}

\newcommand{\MetricSysTpsFourteenHbm}{111.6}

\newcommand{\MetricSysBStarMXFPHbm}{17--18}
\newcommand{\MetricSysBStarMXFPHbmSens}{12--18}

\newcommand{\MetricSysBStarMXFPLpddrSens}{22--33}
\newcommand{\MetricSysBStarMXFPDdrSens}{55--59}

\newcommand{\MetricSysBStarIQSLpddr}{5}
\newcommand{\MetricSysBStarIQSDdr}{10--11}
\newcommand{\MetricSysBStarMXFPOneGHbm}{15--16}
\newcommand{\MetricSysBStarNVFPOneGHbm}{49--58}

\newcommand{\MetricSysAreaOneG}{4.599}

\newcommand{\MetricSysIsoTilesMXFP}{296}
\newcommand{\MetricSysIsoTilesNVFP}{232}

\newcommand{\MetricSysIsoTilesIQS}{192}

\newcommand{\MetricSysOneGEdpPenalty}{0.19}
\newcommand{\MetricSysOneGBSixtyFourEdpSaveLow}{59.1}
\newcommand{\MetricSysOneGBSixtyFourEdpSaveHigh}{59.4}
\newcommand{\MetricSysTpsBSixtyFourFive}{627.7}
\newcommand{\MetricSysTpsBSixtyFourOneG}{1,255.4}
\newcommand{\MetricSysEdpChiralLow}{432.8}
\newcommand{\MetricSysEdpChiralHigh}{439.5}

\newcommand{\MetricSysEdpSaveMXFPPct}{30.6}
\newcommand{\MetricSysEdpSaveNVFPPct}{38.3}

\newcommand{\MetricPPLSevenInt}{9.947}
\newcommand{\MetricPPLEightInt}{10.495}
\newcommand{\MetricPPLFourteenInt}{8.224}
\newcommand{\MetricZSSevenInt}{71.82}
\newcommand{\MetricZSEightInt}{67.08}
\newcommand{\MetricZSFourteenInt}{74.52}
\newcommand{\MetricPPLSevenIntImp}{9.469}
\newcommand{\MetricPPLEightIntImp}{9.173}
\newcommand{\MetricPPLFourteenIntImp}{7.661}
\newcommand{\MetricZSSevenIntImp}{71.28}
\newcommand{\MetricZSEightIntImp}{71.12}
\newcommand{\MetricZSFourteenIntImp}{75.44}
\newcommand{\MetricHitSeven}{8.67}
\newcommand{\MetricRegularSeven}{9.379}
\newcommand{\MetricRegularDiffSeven}{$+0.014\;[+0.001, +0.027]$}
\newcommand{\MetricRegularMeanSeven}{$-0.13\;[-0.75, +0.50]$}
\newcommand{\MetricHitEight}{7.23}
\newcommand{\MetricRegularEight}{8.967}
\newcommand{\MetricRegularDiffEight}{$+0.005\;[-0.006, +0.016]$}
\newcommand{\MetricRegularMeanEight}{$-0.38\;[-0.95, +0.20]$}
\newcommand{\MetricHitFourteen}{8.45}
\newcommand{\MetricRegularFourteen}{7.603}
\newcommand{\MetricRegularDiffFourteen}{$+0.047\;[+0.035, +0.058]$}
\newcommand{\MetricRegularMeanFourteen}{$-0.56\;[-1.19, +0.08]$}
\newcommand{\MetricTransferSevenChiralThreePPL}{9.379}
\newcommand{\MetricTransferSevenChiralThreeMean}{71.36}
\newcommand{\MetricTransferSevenChiralThreeDiff}{$+0.013\;[+0.001, +0.025]$}
\newcommand{\MetricTransferEightChiralThreePPL}{8.980}
\newcommand{\MetricTransferEightChiralThreeMean}{70.72}
\newcommand{\MetricTransferEightChiralThreeDiff}{$+0.018\;[+0.007, +0.029]$}
\newcommand{\MetricTransferSevenIQSPPL}{9.664}
\newcommand{\MetricTransferSevenIQSMean}{70.66}
\newcommand{\MetricTransferSevenIQSDiff}{$-0.286\;[-0.315, -0.257]$}
\newcommand{\MetricTransferEightIQSPPL}{9.177}
\newcommand{\MetricTransferEightIQSMean}{70.46}
\newcommand{\MetricTransferEightIQSDiff}{$-0.197\;[-0.225, -0.170]$}
\newcommand{\MetricTransferSevenQThreeKPPL}{10.087}
\newcommand{\MetricTransferSevenQThreeKMean}{69.65}
\newcommand{\MetricTransferSevenQThreeKDiff}{$-0.708\;[-0.754, -0.663]$}
\newcommand{\MetricTransferEightQThreeKPPL}{9.893}
\newcommand{\MetricTransferEightQThreeKMean}{68.92}
\newcommand{\MetricTransferEightQThreeKDiff}{$-0.913\;[-0.970, -0.857]$}
\newcommand{\MetricTransferSevenAMSSymIPPL}{9.487}
\newcommand{\MetricTransferSevenAMSSymIMean}{71.62}
\newcommand{\MetricTransferSevenAMSSymIDiff}{$-0.108\;[-0.133, -0.084]$}
\newcommand{\MetricTransferEightAMSSymIPPL}{9.216}
\newcommand{\MetricTransferEightAMSSymIMean}{71.29}
\newcommand{\MetricTransferEightAMSSymIDiff}{$-0.236\;[-0.261, -0.212]$}

\newcommand{\MetricTransferSevenMXFPDiff}{$-0.579$ $[-0.634, -0.527]$}

\newcommand{\MetricTransferEightMXFPDiff}{$-0.299$ $[-0.325, -0.273]$}

\newcommand{\MetricTransferSevenNVFPDiff}{$+0.078$ $[+0.050, +0.105]$}

\newcommand{\MetricTransferEightNVFPDiff}{$+0.269$ $[+0.242, +0.296]$}
\newcommand{\MetricFreeSevenChiralThreePPL}{9.702}
\newcommand{\MetricFreeSevenChiralThreeMean}{71.35}
\newcommand{\MetricFreeSevenChiralThreeDiff}{$+0.337\;[+0.307, +0.368]$}
\newcommand{\MetricFreeEightChiralThreePPL}{9.571}
\newcommand{\MetricFreeEightChiralThreeMean}{68.16}
\newcommand{\MetricFreeEightChiralThreeDiff}{$+0.610\;[+0.568, +0.653]$}
\newcommand{\MetricFreeSevenIQSPPL}{11.980}
\newcommand{\MetricFreeSevenIQSMean}{68.97}
\newcommand{\MetricFreeSevenIQSDiff}{$-2.278\;[-2.401, -2.158]$}
\newcommand{\MetricFreeEightIQSPPL}{60.045}
\newcommand{\MetricFreeEightIQSMean}{48.25}
\newcommand{\MetricFreeEightIQSDiff}{$-50.474\;[-54.019, -47.128]$}
\newcommand{\MetricFreeSevenQThreeKPPL}{10.266}
\newcommand{\MetricFreeSevenQThreeKMean}{69.14}
\newcommand{\MetricFreeSevenQThreeKDiff}{$-0.564\;[-0.618, -0.513]$}
\newcommand{\MetricFreeEightQThreeKPPL}{10.162}
\newcommand{\MetricFreeEightQThreeKMean}{69.32}
\newcommand{\MetricFreeEightQThreeKDiff}{$-0.591\;[-0.643, -0.540]$}
\newcommand{\MetricFreeSevenAMSSymIPPL}{9.947}
\newcommand{\MetricFreeSevenAMSSymIMean}{71.82}
\newcommand{\MetricFreeSevenAMSSymIDiff}{$-0.245\;[-0.281, -0.212]$}
\newcommand{\MetricFreeEightAMSSymIPPL}{10.495}
\newcommand{\MetricFreeEightAMSSymIMean}{67.08}
\newcommand{\MetricFreeEightAMSSymIDiff}{$-0.924\;[-0.996, -0.858]$}
\newcommand{\MetricFreeSevenMXFPPPL}{9.958}
\newcommand{\MetricFreeSevenMXFPMean}{70.66}
\newcommand{\MetricFreeSevenMXFPDiff}{$-0.256$ $[-0.296, -0.217]$}
\newcommand{\MetricFreeEightMXFPPPL}{9.278}
\newcommand{\MetricFreeEightMXFPMean}{68.60}
\newcommand{\MetricFreeEightMXFPDiff}{$+0.293$ $[+0.258, +0.329]$}
\newcommand{\MetricFreeSevenNVFPPPL}{9.301}
\newcommand{\MetricFreeSevenNVFPMean}{71.43}
\newcommand{\MetricFreeSevenNVFPDiff}{$+0.401$ $[+0.365, +0.439]$}
\newcommand{\MetricFreeEightNVFPPPL}{8.711}
\newcommand{\MetricFreeEightNVFPMean}{70.67}
\newcommand{\MetricFreeEightNVFPDiff}{$+0.860$ $[+0.807, +0.915]$}
\newcommand{\MetricBlackwellShort}{175.92}
\newcommand{\MetricBlackwellBatch}{\MetricGpuSevenBFourTps{}}
\newcommand{\MetricBlackwellLong}{81.77}
\newcommand{\MetricBlackwellMicro}{570.32}
\newcommand{\MetricAdaSevenBFShort}{60.31}
\newcommand{\MetricAdaSevenBFLong}{59.51}
\newcommand{\MetricAdaSevenBFFour}{227.91}
\newcommand{\MetricAdaSevenBFEight}{442.31}
\newcommand{\MetricAdaSevenIQSShort}{147.76}
\newcommand{\MetricAdaSevenIQSLong}{143.95}
\newcommand{\MetricAdaSevenIQSFour}{516.43}
\newcommand{\MetricAdaSevenIQSEight}{725.33}
\newcommand{\MetricAdaSevenQThreeKShort}{146.04}
\newcommand{\MetricAdaSevenQThreeKLong}{142.05}
\newcommand{\MetricAdaSevenQThreeKFour}{500.22}
\newcommand{\MetricAdaSevenQThreeKEight}{719.09}
\newcommand{\MetricAdaSevenChiralThreeShort}{159.26}
\newcommand{\MetricAdaSevenChiralThreeLong}{154.79}
\newcommand{\MetricAdaSevenChiralThreeFour}{515.74}
\newcommand{\MetricAdaSevenChiralThreeEight}{730.86}
\newcommand{\MetricAdaSevenMXFPShort}{146.95}
\newcommand{\MetricAdaSevenMXFPLong}{143.21}
\newcommand{\MetricAdaSevenMXFPFour}{511.49}
\newcommand{\MetricAdaSevenMXFPEight}{751.42}
\newcommand{\MetricAdaSevenNVFPShort}{142.46}
\newcommand{\MetricAdaSevenNVFPLong}{138.28}
\newcommand{\MetricAdaSevenNVFPFour}{484.50}
\newcommand{\MetricAdaSevenNVFPEight}{761.67}
\newcommand{\MetricAdaEightBFShort}{56.52}
\newcommand{\MetricAdaEightBFLong}{55.79}
\newcommand{\MetricAdaEightBFFour}{211.31}
\newcommand{\MetricAdaEightBFEight}{403.41}
\newcommand{\MetricAdaEightIQSShort}{141.24}
\newcommand{\MetricAdaEightIQSLong}{137.80}
\newcommand{\MetricAdaEightIQSFour}{469.76}
\newcommand{\MetricAdaEightIQSEight}{654.67}
\newcommand{\MetricAdaEightQThreeKShort}{138.58}
\newcommand{\MetricAdaEightQThreeKLong}{135.24}
\newcommand{\MetricAdaEightQThreeKFour}{452.61}
\newcommand{\MetricAdaEightQThreeKEight}{649.36}
\newcommand{\MetricAdaEightChiralThreeShort}{151.25}
\newcommand{\MetricAdaEightChiralThreeLong}{147.45}
\newcommand{\MetricAdaEightChiralThreeFour}{469.28}
\newcommand{\MetricAdaEightChiralThreeEight}{667.36}
\newcommand{\MetricAdaEightMXFPShort}{141.00}
\newcommand{\MetricAdaEightMXFPLong}{137.47}
\newcommand{\MetricAdaEightMXFPFour}{471.03}
\newcommand{\MetricAdaEightMXFPEight}{688.48}
\newcommand{\MetricAdaEightNVFPShort}{136.52}
\newcommand{\MetricAdaEightNVFPLong}{132.74}
\newcommand{\MetricAdaEightNVFPFour}{447.86}
\newcommand{\MetricAdaEightNVFPEight}{697.11}
\newcommand{\MetricAdaSpeed}{2.60--2.68}
\newcommand{\MetricAdaLead}{7.0--11.9}
\newcommand{\MetricBlackLead}{4.7--5.1}

\newcommand{\MetricScalarGlobal}{14.59}
\newcommand{\MetricScalarSearch}{15.79}
\newcommand{\MetricSymSearch}{17.74}
\newcommand{\MetricMirrorGlobal}{17.03}
\newcommand{\MetricMirrorSearch}{18.10}
\newcommand{\MetricMirrorGain}{2.31}
\newcommand{\MetricSymGain}{0.36}
\newcommand{\MetricGroupGain}{1.33}
\newcommand{\MetricWarpPower}{1.65}
\newcommand{\MetricLiftFactor}{3.35}
\newcommand{\MetricPeakCount}{203.9}
\newcommand{\MetricLiftCount}{1.91}
\newcommand{\MetricLiftRatio}{5.7}
\newcommand{\MetricSubBefore}{1.14}
\newcommand{\MetricSubAfter}{0.20}
\newcommand{\MetricUnderflows}{1,492}
\newcommand{\MetricStepBefore}{9.37}
\newcommand{\MetricStepAfter}{9.47}
\newcommand{\MetricNaiveLoss}{0.32--0.64}
\newcommand{\MetricLeakCount}{242,988}

\newcommand{\MetricLossWide}{0.095}
\newcommand{\MetricLossNarrow}{0.13}

\newcommand{\MetricEncodeGpu}{25.8, 120.8, 129.7 and 250.0}
\newcommand{\MetricEncodeRate}{50.9--54.0}
\newcommand{\MetricEncodeCpu}{95.9, 410.6, 436.5 and 816.7}
\newcommand{\MetricAdaCopy}{913.4}
\newcommand{\MetricBlackCopy}{1,521.3}
\newcommand{\MetricCopyOne}{85.2--87.0}
\newcommand{\MetricCopyFour}{70.8--73.4}

\newcommand{\MetricAdaSpread}{0.012}
\newcommand{\MetricBlackLag}{1.6--6.0}
\newcommand{\MetricWaitIQ}{63.3}
\newcommand{\MetricWaitChiral}{36.9}

\newcommand{\MetricConflicts}{1.19--1.23}
\newcommand{\MetricUpBarrier}{0.91--4.29}
\newcommand{\MetricDownBarrier}{0.05--0.18}
\newcommand{\MetricGlobalPenalty}{8.5--22.9}
\newcommand{\MetricLookupArea}{338}
\newcommand{\MetricSmallArea}{6,468}
\newcommand{\MetricLargeArea}{13,663}
\newcommand{\MetricSmallRatio}{2.39}
\newcommand{\MetricLargeRatio}{5.05}
\newcommand{\MetricReadEnergy}{2.03--4.33}
\newcommand{\MetricReadLeak}{0.79--2.18}
\newcommand{\MetricFullRatio}{5.10--10.81}
\newcommand{\MetricPortRatio}{9.80--20.79}
\newcommand{\MetricToggleGap}{0.04--0.52}
\newcommand{\MetricToggleQwen}{40.08}
\newcommand{\MetricToggleWhisper}{40.12}
\newcommand{\MetricRealPpl}{9.3646}
\newcommand{\MetricDequantPpl}{9.3656}
\newcommand{\MetricSignedLoss}{-0.000105}
\newcommand{\MetricAbsLoss}{0.0020}
\newcommand{\MetricIntSeven}{$-0.103$ $[-0.125,-0.081]$}
\newcommand{\MetricIntEight}{$-0.211$ $[-0.234,-0.188]$}
\newcommand{\MetricIntFourteen}{$-0.105$ $[-0.127,-0.083]$}
\newcommand{\MetricHitValue}{11.9--15.9}
\newcommand{\MetricHitDown}{8.3--10.0}
\newcommand{\MetricHitRot}{4.89}

\newcommand{\MetricAdaFour}{4.8--6.5}
\newcommand{\MetricAdaEightIQ}{0.8--1.9}
\newcommand{\MetricAdaEightQ}{1.6--2.8}
\newcommand{\MetricFixedAda}{1.37}
\newcommand{\MetricFixedBlack}{1.86}

\newcommand{\MetricFixedLead}{20.5--30.3}
\newcommand{\MetricGenericTps}{628.7 and 581.9}
\newcommand{\MetricNativeIQ}{323.9 and 318.3}
\newcommand{\MetricNativeQ}{304.7 and 297.4}

\begin{document}
\raggedbottom
\bstctlcite{IEEEexample:BSTcontrol}

\title{\PaperTitle}
\PaperAuthors

\maketitle

\begin{abstract}
In bandwidth-bound small-batch LLM decoding, four-bit microscaling (\MXFP{}, \NVFP{}) requires 4.25--4.50 bits per weight, whereas sub-four-bit formats lose accuracy on symmetric grids, unpack split planes (\QThreeK{}), or use 2~KiB tables (\IQS{}) that enlarge decoders. We propose \Chiral{}, a $(b{+}0.50)$-bit mirrored-coset family built from fixed analytical distributions with 4,096-token calibration for weighted per-block encoding. Each 14-byte \ChiralThree{} block packs 32 three-bit indices, four two-bit selectors, and one eight-bit scale; reflection and scale-residue switching fit regular and exact-zero grids in \MetricChiralTableBytes{}~B. A register-resident GPU kernel scales eight-weight integer partial sums in FP32, and a six-stage 28~nm tile sums all 32 products before scaling. One fixed table beats \MXFP{} and evaluated sub-four-bit baselines in perplexity across 1.5B--14B models (\AMSSymI{} on 7B--14B), reaching \MetricZSFourteenChiral{}\% Qwen2.5-14B zero-shot accuracy versus \MetricZSFourteenBF{}\% for \BF{} weights under A8 activations. Across five A8 SIMT kernels versus \BF{} cuBLAS (with \BF{} activations), \ChiralThree{} leads at batch one on RTX~4090 (\MetricAdaSpeed{}$\times$). On RTX~5090, it achieves \MetricGpuSpeedupBOneLow{}--\MetricGpuSpeedupBOneHigh{}$\times$ at batch one behind \IQS{} and four-bit kernels, and leads \IQS{} by \MetricBlackLead{}\% at batch four in the high-latency regime. At 500~MHz, 28~nm pre-layout synthesis cuts tile area by \MetricAreaFiveSaveVsIQS{}\% and Whisper-trace power by \MetricPwrFiveSaveVsIQS{}\% below \IQS{}. For single-stream Qwen2.5-7B ($L{=}1024$), a 256-tile HBM2E model projects \MetricSysSaveMXFPPct{}\% and \MetricSysSaveNVFPPct{}\% lower energy for seven projections and KV traffic than \MXFP{} and \NVFP{}.
\end{abstract}

\glsresetall

\begin{IEEEkeywords}
Large language model inference, low-bit quantization, mirrored-coset number format, hardware--software co-design, GPU kernel mapping, low-power ASIC microarchitecture.
\end{IEEEkeywords}

\section{Introduction}
\label{sec:intro}

In autoregressive decoding at small batch sizes, each new token requires a pass over billions of weights with little reuse. Weight traffic therefore dominates latency and energy on bandwidth-limited devices~\cite{williams2009roofline,horowitz2014energy}. Reducing traffic in local \gls{llm} inference requires a representation that preserves accuracy and decodes efficiently on both commodity \glspl{gpu} and dedicated silicon.

Four-bit microscaling offers simple scalar \texttt{E2M1} decoders. Including scale metadata, OCP \MXFP{}~\cite{rouhani2023microscaling,ocp2023mx} requires 4.25 bits per weight (\bpw{}) and NVIDIA \NVFP{}~\cite{nvidia2024blackwell,nvidia2025nvfp4} requires 4.50. Finer scaling improves accuracy but adds traffic and complicates accumulation.
Below four bits, \QThreeK{}~\cite{gerganov2023llamacpp} requires cross-plane reassembly, while \IQS{}~\cite{gerganov2023llamacpp} trades a fast shared-memory lookup on a \gls{gpu} for a large decoder on each dedicated tile. Compact symmetric 3.50-\bpw{} codebooks, represented by our symmetric adaptive-microscaling baselines \AMSSymI{} and \AMSSymE{} (\Cref{sec:bg_formats}), limit the available reconstruction levels because negating a symmetric row leaves it unchanged.

\begin{figure*}[!t]
\centering
\includegraphics[width=\textwidth]{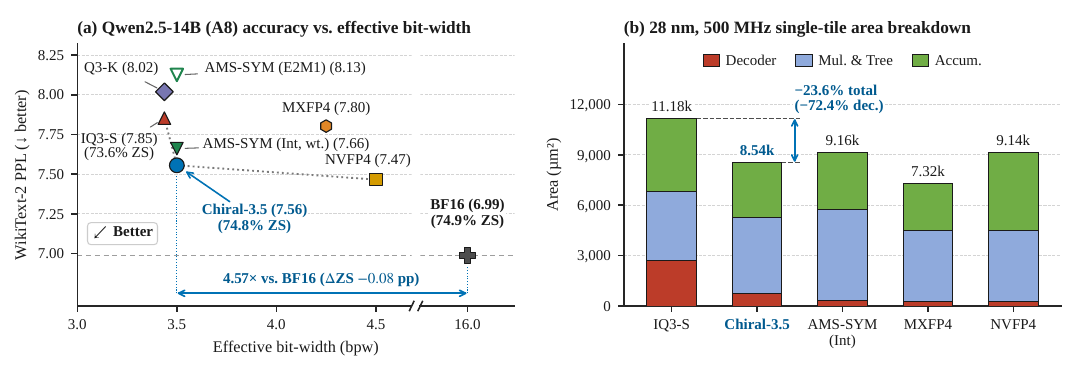}
\caption{Accuracy versus effective bit-width and decoder cost. (a)~WikiText-2 perplexity (PPL) and zero-shot accuracy (ZS) on Qwen2.5-14B with block-32 INT8 activations (A8); the broken axis includes \BF{} at $4.57\times$ the per-projection weight storage of \ChiralThree{} ($16/3.50$). (b)~Tile and decoder areas at 28~nm, 500~MHz, and 32 multiply--accumulates per cycle, reflecting both grid structure and operand width (\Cref{sec:eval_ppa}).}
\label{fig:pareto_area}
\end{figure*}

We propose \Chiral{}, a $(b{+}0.50)$-\bpw{} mirrored-coset numeric family whose codebooks derive from fixed analytical distributions and whose per-block encoder uses 4,096 calibration tokens. Its 3.50-\bpw{} instance, \ChiralThree{}, stores two asymmetric rows and reconstructs two more by reversing the index and negating the result, while the low bits of the block scale select a second grid with an exact zero for heavy-tailed blocks. Both grids fit in \MetricChiralTableBytes{} bytes; across four models \ChiralThree{} falls between \NVFP{} and \MXFP{} in perplexity while supporting a register-resident \gls{gpu} kernel and a dedicated 28~nm tile (\Cref{fig:pareto_area}).

We make four contributions.
\begin{enumerate}
\item \textbf{\Chiral{} Numeric Family and \ChiralThree{} Format.} We formulate a $(b{+}0.50)$-\bpw{} mirrored-coset family for $b \in \{2,3,4\}$ from fixed analytical distributions, paired with a deterministic integer encoder using 4,096-token diagonal channel weighting. In \ChiralThree{}, scale-residue switching selects an exact-zero codebook within the \MetricChiralTableBytes{}-byte 6-bit decoded table ($W{=}6$). On Gaussian blocks, the analytical Lloyd--Max partition improves signal-to-quantization-noise ratio over eight-level scalar quantization without fitting the codebook to model weights.
\item \textbf{Register-Resident \gls{gpu} Mapping.} Our \texttt{PRMT} and \texttt{\_\_dp4a} kernel cuts \gls{sass} instruction count by 38\% and accelerates single-layer projections by 20--49\% over \texttt{constexpr} array indexing on RTX~5090. We also characterize how scalar unpacking and per-\gls{sm} shared memory shape cross-generation \gls{gpu} throughput across batch sizes.
\item \textbf{Unified Microarchitecture and Cycle-Accurate Memory Modeling.} We implement five formats in a six-stage, 32-\gls{mac}/cycle tile with bit-exact finite-saturating FP32 \gls{rne}. We couple the synthesized tiles to CACTI~7 \gls{sram} models and cycle-accurate main-memory simulation to separate compute and data movement costs.
\item \textbf{Cross-Platform Validation.} We validate that one fixed \MetricChiralTableBytes{}-byte table generalizes across 1.5B--14B model families, quantify the batch sizes and memory tiers where 3.50-\bpw{} storage improves \gls{gpu} throughput or lowers multi-tile \gls{npu} energy, and isolate memory-dependency stalls from shared-memory bank conflicts on RTX~4090.
\end{enumerate}

\section{Background and Quantitative Motivation}
\label{sec:background}

\subsection{Low-Bit Block Formats for LLM Decoding}
\label{sec:bg_formats}

Low-bit formats amortize scale metadata over groups of weights. The choice of grouping and reconstruction rule determines both the precision available to each weight and the work required to decode it (\Cref{tab:formats}).

\textbf{4-Bit Microscaling Formats (\MXFP{} and \NVFP{}).}
Shifting out the half-unit fraction maps \texttt{E2M1} values directly to signed integers. In \MXFP{}~\cite{rouhani2023microscaling,ocp2023mx}, the scale doubles at each step, so a large outlier can leave most weights clustered on just a few of the seven nonzero magnitudes. \NVFP{}~\cite{nvidia2025nvfp4} limits this effect with finer local scales over shorter groups, at the cost of two independent scale multiplications per 32-\gls{mac} cycle.

\textbf{Sub-4-Bit GGUF Formats (\QThreeK{} and \IQS{}).}
For the same 110-byte superblock, the two \texttt{llama.cpp} formats~\cite{gerganov2023llamacpp} incur different unpacking costs. \QThreeK{} combines 2-bit low-order payload bytes with separate high-bit masks and reassembles scales across byte boundaries. \IQS{} merges low-order quantized payload bytes and high-bit planes into a 9-bit lattice address for every four weights, then applies four explicit signs. Odd lattice magnitudes exclude individual zeros in a nonzero block.

\textbf{Symmetric Sub-4-Bit Codebooks (\AMSSym{}).}
For an equal-storage symmetric 3.50-\bpw{} comparison, we construct two adaptive-microscaling baselines (\AMSSym{}) whose rows satisfy $-S=S$, so negation leaves each grid unchanged. Our software reference \AMSSymE{} shares a mantissa bit across four weights, while the integer baseline \AMSSymI{} expands eight stored magnitudes into $\pm\{2,11,20,33\}$ and $\pm\{6,15,26,44\}$ in \gls{rtl}. \AMSSym{} also differs from \ChiralThree{} in sub-block grouping (4 vs.\ 8 weights), decoded width $W$, and zero-mode support (\Cref{tab:formats}), providing an overall symmetric 3.50-\bpw{} reference design. We evaluate both uniform and diagonal importance weighting on \AMSSymI{}.

\begin{table*}[!t]
\centering
\caption{\small Structural Comparison of Low-Bit Block Formats Evaluated for Autoregressive LLM Decoding}
\label{tab:formats}
\footnotesize
\setlength{\tabcolsep}{4.2pt}
\begin{tabular*}{\textwidth}{@{\extracolsep{\fill}}lcccccc@{}}
\toprule
Format & Block / Sub-Block & Scale Metadata & LUT Size & Eff. \bpw & MAC Width $W$ & Per-Elem. Zero \\
\midrule
\BF{} (ref.) & 1 & None (per-element FP) & 0~B & 16.00 & FP & Yes \\
\MXFP{}~\cite{rouhani2023microscaling,ocp2023mx} & 32 & 8b E8M0 shared exp. & 0~B (E2M1) & 4.25 & 5b & Yes \\
\NVFP{}~\cite{nvidia2025nvfp4} & 16 & 8b E4M3FN + FP32 tensor & 0~B (E2M1) & 4.50 & 5b & Yes \\
\midrule
\QThreeK{}~\cite{gerganov2023llamacpp} & 256 / 16 & 6b sub-scales + FP16 super & 0~B (3b int) & 3.44 & --- & Yes \\
\IQS{}~\cite{gerganov2023llamacpp} & 256 / 32 (4D) & 4b sub-scales + FP16 super & 2,048~B (512$\times$4B) & 3.44 & 5b & No (odd grid) \\
\AMSSymE{} & 32 / 4 & 8b E5M3 + 8$\times$1b & 0~B (E2M1) & 3.50 & --- & Shared bit 0 \\
\AMSSymI{} & 32 / 4 & 8b E5M3 + 8$\times$1b & 8~B (8 mag.) & 3.50 & 7b & Block-only \\
\textbf{\ChiralThree{} (Ours)} & \textbf{32 / 8} & \textbf{8b E5M3 + 4$\times$2b coset} & \textbf{32~B (4$\times$8 byte-packed int6)} & \textbf{3.50} & \textbf{6b} & \textbf{Yes ($i \bmod 4 = 0$)} \\
\bottomrule
\end{tabular*}
\par\vspace{2pt}
\raggedright\footnotesize
The fixed \AMSSymI{} grid peaks at 44 ($W{=}7$), while \ChiralThree{} is rescaled to peak 31 ($W{=}6$). Both \AMSSym{} variants use symmetric rows ($-S=S$) and 14~B per 32 weights, but only \AMSSymE{} admits an individual zero when the shared bit is zero. $W$ is the signed weight width at the Stage-1 multiplier input in \acrshort{rtl}. Effective \bpw{} includes block metadata (for \NVFP{}, the 32-bit per-tensor scale amortizes to negligible overhead and rounds to 4.50~\bpw{}).
\end{table*}

\subsection{Quantitative Motivation}
\label{sec:motivation}

\textbf{Decoder Area Versus Quantization Accuracy.}
A 2~KiB \IQS{} table fits easily in the shared memory of a \gls{gpu} \gls{sm}. Replicating the lookup for a 32-\gls{mac}/cycle tile consumes 24.2\% of its area (\Cref{fig:pareto_area}(b)). A compact symmetric decoder saves area, but even with importance weighting \AMSSymI{} trails \ChiralThree{} in perplexity. Asymmetric rows increase grid density without replicating a large lookup table.

\begin{figure}[!t]
\centering
\includegraphics[width=\columnwidth]{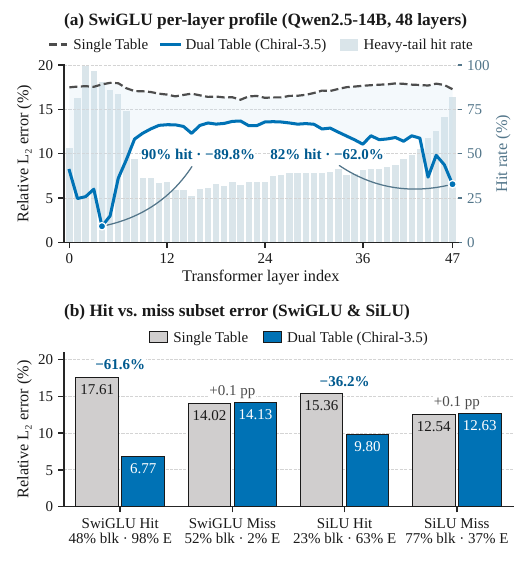}
\caption{Single- and dual-table W6 reconstruction of Qwen2.5-14B activations over one 512-token window across 48 layers. (a)~Per-layer heavy-tail hit rate and relative $L_2$ error reduction on SwiGLU inputs. (b)~Hits account for 47.8\% of all 10.62M SwiGLU blocks and 97.6\% of signal energy $E$, cutting relative $L_2$ error from 17.61\% to 6.77\% ($+0.1$~\acrshort{pp} on misses).}
\label{fig:swiglu}
\end{figure}

\textbf{Heavy-Tailed Activations Without Extra Metadata.}
A few large SwiGLU~\cite{shazeer2020glu} outputs feeding the FFN down projection can set the scale for a block whose other values cluster near zero. We test whether a grid with an exact zero and wider outer intervals helps by applying the W6 tables of \Cref{sec:format} to a single 512-token window (10,616,832 contiguous 32-element activation blocks per tensor across all 48 Qwen2.5-14B layers). On blocks selecting the heavy-tail grid (hits), relative $L_2$ error drops by 10.84~\gls{pp} versus the regular grid alone (\Cref{fig:swiglu}).

\begin{figure*}[!t]
\centering
\includegraphics[width=\textwidth]{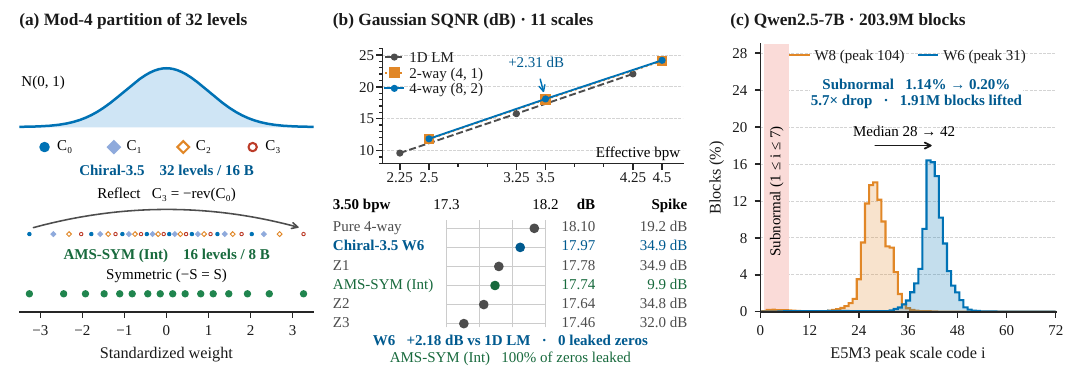}
\caption{Analytical codebooks and scale precision. (a) Reflection generates the two missing rows in the modulo-four partition of the 32 ordered Gaussian centroids. (b) The upper plot compares Gaussian SQNR across storage budgets. The lower panel compares Gaussian and sparse-spike SQNR at 3.50~\bpw{}. (c) The histograms show peak-derived E5M3 scale codes for Qwen2.5-7B before block search at W8 and W6.}
\label{fig:math_codebook}
\end{figure*}

Hits carry most of the signal energy, so switching reduces overall SwiGLU relative $L_2$ error from \MetricSwiGLUSingleErr{}\% to \MetricSwiGLUDualErr{}\%, a relative reduction of \MetricSwiGLURed{}\% in $L_2$ error and \MetricSwiGLUMseRed{}\% in \gls{mse}. On smoother SiLU outputs (the FFN gate projection), the hit rate is \MetricSiLUHit{}\% and error falls by \MetricSiLURed{}\% (\MetricSiLUSingleErr{}\% to \MetricSiLUDualErr{}\%). In deployed W3.5A8 inference, activations stay at A8 and grid switching applies to weights, where hit rates are much lower (\Cref{tab:ablations}(c)).

\section{The \Chiral{} Numeric Family and Format Design}
\label{sec:format}

\subsection{System and Co-Design Overview}
\label{sec:overview}

\begin{figure*}[!t]
\centering
\includegraphics[width=\textwidth]{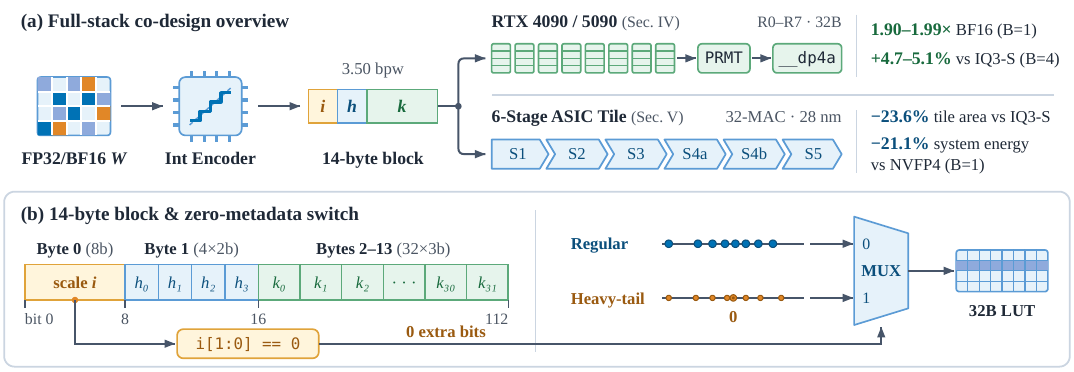}
\caption{\ChiralThree{} encoding and execution. (a)~Both backends consume the same 14-byte block. The reported GPU gains are for RTX~5090, the tile area for 28~nm at 500~MHz, and the simulated energy for seven projections and KV traffic on 256 tiles with HBM2E. (b)~The two low scale bits select the regular or exact-zero heavy-tail grid without extra metadata. For row reflection see \Cref{fig:math_codebook}(a).}
\label{fig:overview}
\end{figure*}

A deterministic integer encoder runs offline to compress \BF{} or FP32 projection weights using diagonal channel importance $\mathbb{E}[x_j^2]$ calibrated on 4,096 text tokens. Both backends decode the same 14-byte block and use the same block-32 A8 activation format (\Cref{fig:overview}(a)): the register-resident \gls{gpu} kernel (\Cref{sec:gpu}) scales eight-weight integer partial sums and accumulates them in FP32, whereas the six-stage 28~nm tile (\Cref{sec:hardware}) sums all 32 integer products before block scaling and rounding.

\subsection{Chiral Mirrored Cosets and Parameterized Family}
\label{sec:cosets}

\textbf{Analytical construction.}
A shared row selector gives a group of eight weights access to 32 reconstruction levels while each weight carries only three index bits (\Cref{fig:math_codebook}(a)). For a standard Gaussian, the optimal eight-level scalar Lloyd--Max quantizer~\cite{lloyd1982least,max1960quantizing} gives a signal-to-quantization-noise ratio (SQNR) of \MetricScalarGlobal{}~dB with one global scale. Searching 11 candidate scales independently for each block raises the SQNR of the scalar reference to \MetricScalarSearch{}~dB. Two symmetric eight-level grids such as \AMSSymI{} reach \MetricSymSearch{}~dB. Negating either symmetric row leaves it unchanged, limiting the union to 16 levels.

Odd symmetry of the ordered Gaussian Lloyd--Max centroids $\mathcal L_{32}=\{\ell_0<\cdots<\ell_{31}\}$ gives $\ell_{31-m}=-\ell_m$, so partitioning this list by rank modulo four places opposite centroids in separate rows. From $31-(4j+h)=4(7-j)+(3-h)$ we obtain
\[
\begin{aligned}
 C_h&=(\ell_{4j+h})_{j=0}^{7},\qquad h=0,1,2,3,\\
 C_3&=-\mathrm{rev}(C_0),\quad C_2=-\mathrm{rev}(C_1).
\end{aligned}
\]
Thus two rows span all 32 centroids. Rounding $32\ell_m$ to integers packs the two stored rows into 16~B. On ten sets of 4,096 Gaussian blocks, the four-way grid reaches \MetricMirrorGlobal{}~dB globally and \MetricMirrorSearch{}~dB with scale search, gaining \MetricMirrorGain{}~dB over scalar search and \MetricSymGain{}~dB over \AMSSymI{}.

\textbf{Group size and storage.}
Four rows per eight weights balance marginal SQNR gain and storage (\Cref{fig:math_codebook}(b)). With $k$ selector bits per $n$ weights, storage is $b+1/4+k/n$~\bpw{}. For $b\in\{2,3,4\}$, we compare scalar quantization ($k=0$) with $(n,k)\in\{(8,1),(4,1),(8,2),(4,2),(2,1)\}$. At $(b,n,k)=(3,8,2)$, the first quarter bit of selector storage per weight improves SQNR by \MetricMirrorGain{}~dB. Spending another quarter bit at $(3,4,2)$ adds \MetricGroupGain{}~dB. The $(3,8,2)$ layout occupies 14~B and shares its two-byte header structure with the other index widths.

For 32 weights, the \Chiral{} family with per-element index width $b \in \{2, 3, 4\}$ bits allocates a fixed 2-byte header plus $32b/8 = 4b$ payload bytes per block:
\begin{equation}
\label{eq:block_bytes}
\text{Bytes}_{32}(b) = 2 + 4b, \quad \text{\bpw}(b) = \frac{8(2 + 4b)}{32} = b + 0.50.
\end{equation}
This parameterization yields three aligned instances: \ChiralTwo{} (10~B, \MetricChiralTwoBpw{}~\bpw{}), \ChiralThree{} (14~B, \MetricChiralBpw{}~\bpw{}), and \ChiralFour{} (18~B, \MetricChiralFourBpw{}~\bpw{}). Byte~0 stores the unsigned 8-bit \texttt{E5M3} scale code $i$ with exponent bias 15. Let $e=i\gg3$ and $m=i\mathbin{\&}7$. The decoded scale is
\[
s(i)=\begin{cases}
+0 & i=0,\\
m\,2^{-17} & 1\le i\le7,\\
(8+m)\,2^{e-18} & 8\le i\le247,\\
\text{invalid} & 248\le i\le255.
\end{cases}
\]
Byte~1 holds the selectors, followed by 32 unsigned $b$-bit indices packed in little-endian bit order.

In \ChiralTwo{} and \ChiralThree{}, a 2-bit selector $h_g\in\{0,1,2,3\}$ chooses one of two stored asymmetric rows or their reflections for each of four contiguous eight-weight groups.
\begin{equation}
\label{eq:mirror_coset}
\hat{q}(h, k) =
\begin{cases}
\phantom{-}C_h[k], & h \in \{0, 1\}, \\
-C_{3-h}\!\left[(2^b - 1) - k\right], & h \in \{2, 3\}.
\end{cases}
\end{equation}
The decoder complements the low selector bit and the index to reflect a row without an adder. The reconstructed weight at position $8g+j$ is $s(i)\,\hat q(h_g,k_{8g+j})$. For \ChiralTwo{}, the regular rows are $(-87,-30,4,40)$ and $(-66,-21,12,52)$, replaced at $i\bmod 4=0$ by $(-87,-15,0,25)$ and $(-56,-7,0,38)$.

\ChiralFour{} retains reflection but uses a single table for all scale residues. Each of eight groups of four weights uses a 1-bit selector $h_g\in\{0,1\}$ to choose the stored row or its reflection. The 16-byte row ($W=7$) is
\[
\begin{aligned}
C={}&(-52,-37,-29,-22,-17,-12,-7,-3,\\
     &\phantom{(}1,5,10,14,19,25,32,43).
\end{aligned}
\]
Weight $4g+j$ equals $s(i)$ times $C[k_{4g+j}]$ for $h_g=0$ or $-C[15-k_{4g+j}]$ for $h_g=1$.

All rows derive from fixed distributions before any model calibration. \ChiralTwo{} uses 16-level Gaussian and 13-level Laplace Lloyd--Max grids, \ChiralFour{} takes the even indices of $\mathcal L_{32}$, and \AMSSymI{} splits the positive half of the 16-level Gaussian grid.

For the \ChiralThree{} zero mode, we negate odd ranks of the seven increasing positive 15-level Gaussian centroids, append zero, sort and round at peak 44. For each rounded entry $u$, the companion uses $\mathrm{round}(44\,\mathrm{sgn}(u)|u/44|^{\MetricWarpPower{}})$. We rescale the original and companion rows to peaks 104 and 88, respectively, then round again to obtain the W8 prototype.

We reduce the decoded width to $W{=}6$ by mapping each W8 entry to $\mathrm{round}(w_8\cdot31/104)$ (\Cref{tab:w6_lut}). In preliminary Yosys synthesis, this change cuts the six-stage standard-cell count by 18.0\% (49,294 to 40,431). Across three Whisper-Base projection blocks, mean two-sided relative $L_2$ error changes by $-0.34$~\gls{pp} (15.32\% to 14.98\%). On full Qwen2.5-7B and Llama-3.1-8B models, paired 95\% \glspl{ci} for W6--W8 zero-shot differences span zero. All default \ChiralThree{} inference evaluations reuse \Cref{tab:w6_lut} unchanged; only the W8, regular-only, and synthetic pure-table ablations modify the table.

\textbf{Subnormal scales.}
Reducing the peak divisor multiplies the unrounded block scale by $104/31\approx\MetricLiftFactor{}$. Across \MetricPeakCount{} million Qwen2.5-7B blocks, \MetricLiftCount{} million peak codes move from zero or subnormal ($i\le7$) to normal (\Cref{fig:math_codebook}(c)). Nonzero subnormal occupancy falls \MetricLiftRatio{}$\times$ from \MetricSubBefore{}\% to \MetricSubAfter{}\%, zero underflows fall from \MetricUnderflows{} to zero, and the median code rises from 28 to 42. Blocks that move into the normal range avoid relative steps of 14--100\%. Across all blocks, redistribution among normal mantissas shifts the mean step from \MetricStepBefore{}\% to \MetricStepAfter{}\%.

\begin{table}[!t]
\centering
\caption{\small Canonical 32-Byte W6 Integer Lookup Table for \ChiralThree{}}
\label{tab:w6_lut}
\footnotesize
\setlength{\tabcolsep}{3.5pt}
\begin{tabular*}{\columnwidth}{@{\extracolsep{\fill}}lccrrrrrrrr@{}}
\toprule
Mode & Row & $h$ & $k{=}0$ & $1$ & $2$ & $3$ & $4$ & $5$ & $6$ & $7$ \\
\midrule
Regular & $C_0$ & 0 & $-31$ & $-17$ & $-10$ & $-4$ & $1$ & $6$ & $12$ & $19$ \\
($i \bmod 4 \neq 0$) & $C_1$ & 1 & $-26$ & $-15$ & $-9$ & $-3$ & $2$ & $7$ & $13$ & $22$ \\
\midrule
Zero / Heavy-Tail & $C_0^{(0)}$ & 0 & $-31$ & $-18$ & $-10$ & $-3$ & $0$ & $6$ & $13$ & $23$ \\
($i \bmod 4 = 0$) & $C_1^{(0)}$ & 1 & $-26$ & $-10$ & $-4$ & $-1$ & $0$ & $2$ & $7$ & $16$ \\
\bottomrule
\end{tabular*}
\par\vspace{2pt}
\raggedright\footnotesize
The decoder stores rows 0 and 1 and generates rows 2 and 3 by reflection, with $C_2[k] = -C_1[7-k]$ and $C_3[k] = -C_0[7-k]$ (analogously for $C_2^{(0)}, C_3^{(0)}$). All 32 stored entries fit within signed 6-bit integers $[-31, 31]$.
\end{table}

\subsection{Scale-Residue Switching for Heavy-Tailed Blocks}
\label{sec:bimodal}

The activation study in \Cref{sec:motivation} motivates two codebooks: a regular grid with dense mid-range spacing and a heavy-tail grid with an exact zero and wider outer intervals. For \ChiralThree{}, an explicit mode bit would expand a 112-bit block to 113 bits, breaking byte alignment and increasing traffic.

\ChiralTwo{} and \ChiralThree{} eliminate that metadata overhead by coupling table selection to the two least-significant mantissa bits of the 8-bit block scale code $i$:
\begin{equation}
\label{eq:bimodal_rule}
\mathcal{T}(i) =
\begin{cases}
\{C_0^{(0)}, C_1^{(0)}\}, & i \bmod 4 {=} 0 \;\; (\text{zero/heavy-tail}), \\
\{C_0, C_1\}, & i \bmod 4 {\neq} 0 \;\; (\text{regular}).
\end{cases}
\end{equation}
The decoder tests $i\bmod4=0$ with a single two-input NOR gate on the two lowest bits of Byte~0, adding negligible area and delay.

The encoder searches up to 11 scale codes around the analytical peak scale. Regular candidates use $\{C_0,C_1\}$ on codes with $i\bmod4\neq0$ (skipping multiples of four), while every fourth code ($i\bmod4=0$) selects $\{C_0^{(0)},C_1^{(0)}\}$ at a fourfold coarser step equivalent to \texttt{E5M1}. When a nonzero block contains any exact zero, the encoder aligns the center to a multiple of four and searches $i=\text{center}+4k$ for $k\in\{-5,\ldots,5\}$ (a span of $\pm20$ codes clamped to $[4,244]$; all-zero blocks encode as $i{=}0$). The search trades scale resolution for lower reconstruction error on heavy-tailed blocks (\Cref{fig:swiglu}).

\textbf{Cost of exact zeros.}
Reserving a scale residue preserves more Gaussian precision than modifying every row (\Cref{fig:math_codebook}(b)). Naive zero fixes (snapping the smallest-magnitude entry Z1, alternating signs Z2, free mixing Z3, or forcing zero-containing groups onto the zero table) lose \MetricNaiveLoss{}~dB on Gaussian blocks. On ReLU-clipped Gaussian blocks, Z3 maps \MetricLeakCount{} of 655,536 input zeros (37.1\%) to nonzero values. Residue switching preserves every input zero and loses only \MetricLossWide{}~dB at $W{=}8$ and \MetricLossNarrow{}~dB at $W{=}6$. On sparse spikes it matches Z1, while \AMSSymI{} maps 100\% of input zeros to nonzero values.

\subsection{Bit-Exact Encoding With Diagonal Importance Weights}
\label{sec:encoding}

To protect salient input channels without runtime scaling metadata, the offline encoder weights each squared error by the diagonal channel importance $w_j=\mathbb{E}[x_j^2]$. For \ChiralTwo{} and \ChiralThree{}, the block objective is
\begin{equation}
\label{eq:weighted_obj}
\begin{aligned}
\min_{i,\{h_g\},\{k\}} &\sum_{g=0}^{3} \sum_{j=0}^{7} w_{8g+j} \\[-4pt]
&\times \bigl(W_{8g+j} - s(i)\,\hat{q}_{\mathcal{T}(i)}(h_g, k_{8g+j})\bigr)^2.
\end{aligned}
\end{equation}
For \ChiralFour{}, the objective sums over $g=0,\ldots,7$ and $j=0,\ldots,3$, replacing $8g+j$ with $4g+j$ throughout and applying the 1-bit reflection rule above. At each candidate scale, groups independently minimize weighted error over selectors and nearest indices. For block-32 A8 activations, each 32-element group uses symmetric scale $s_a = \max_j |x_j|/127$ in FP32 and rounds $x_j/s_a$ via \gls{rne} into $[-127,127]$, mapping all-zero blocks to zero scale and zero codes.

Our verification reference uses exact fixed-width integers for dyadic scale decoding, weighted distortion scoring, and block dot products (\Cref{sec:eda_flow}). In our C++/CUDA equivalence verification suite (block encoding, decoding, matched-configuration GEMM, and weighted encoding), multithreaded C++ CPU and CUDA GPU reference execution produce bit-identical encoded byte streams and decoded dot products. The benchmarked end-to-end \gls{gpu} decode kernel (\Cref{sec:gpu}) and the 28~nm \gls{rtl} tile (\Cref{sec:hardware}) consume these identical 14-byte blocks and execute distinct accumulation paths: the \gls{gpu} kernel scales eight-weight integer partial sums and accumulates in FP32 via \texttt{fmaf} and warp reduction, whereas the \gls{rtl} tile sums all 32 integer products before block scaling and finite-saturating \gls{rne}.

We measure offline integer encoding times for Qwen2.5-1.5B, Qwen2.5-7B, Llama-3.1-8B and Qwen2.5-14B. On one RTX~5090, the four models take \MetricEncodeGpu{}~s, respectively (\MetricEncodeRate{} million weights/s). On a 176-thread CPU, the corresponding times are \MetricEncodeCpu{}~s.

\section{Software Mapping on Off-the-Shelf GPUs}
\label{sec:gpu}

\subsection{Register-Resident \texttt{PRMT} Decoding}
\label{sec:gpu_prmt}

\begin{figure}[!t]
\centering
\includegraphics[width=\columnwidth]{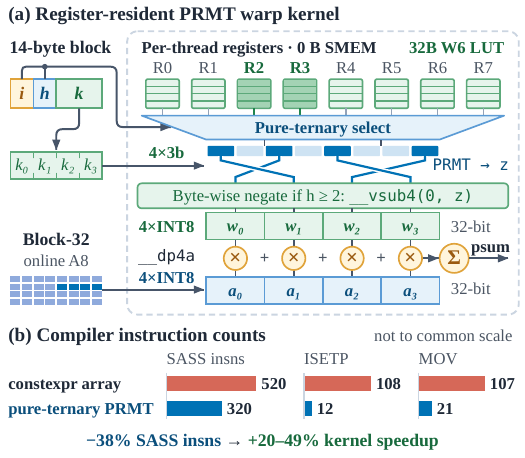}
\caption{Register-resident \ChiralThree{} decoding. (a)~Each lane decodes 8 weights via \texttt{PRMT} and two \texttt{\_\_dp4a} instructions into a local 32-bit integer partial sum (\texttt{psum}), then executes 8~weights/lane $\to$ FP32 FMA $\to$ warp reduction without shared memory. (b)~On RTX~5090, replacing \texttt{constexpr} array indexing with ternary register selection reduces \acrshort{sass} instructions by 38\% and \texttt{ISETP} instructions by 89\%.}
\label{fig:gpu_prmt}
\end{figure}

Each thread packs the signed W6 entries of \Cref{tab:w6_lut} into eight 32-bit table words, one byte per entry (\Cref{fig:gpu_prmt}(a)). This removes the shared-memory lookup that \IQS{} uses to avoid constant-cache serialization under warp divergence.

For each 14-byte block, a thread selects the grid from $i\bmod4$ and extracts four 3-bit indices at a time. For mirrored rows ($h_g\ge2$), it XORs each index with 7 before executing the \gls{ptx} byte-permute instruction \texttt{prmt.b32} and negates the four output bytes of word $z$ independently with \texttt{\_\_vsub4(0, z)}. Other rows use the permuted bytes directly. Two \texttt{\_\_dp4a} instructions per lane combine the eight decoded bytes with eight A8 activations into a local 32-bit integer partial dot product; each lane then scales that partial sum by the block weight and activation scales and accumulates into FP32 via \texttt{fmaf}, followed by warp-level FP32 reduction before rounding to \BF{}.

On Blackwell (\texttt{sm\_120}), indexing a \texttt{constexpr} array by the runtime grid flag $(i\bmod4=0)$ and row selector $h_g$ causes \texttt{nvcc} to emit a sequence of predicated instructions. A branchless tree of ternary register selections feeding \texttt{prmt.b32} cuts \gls{sass} instructions per inner unroll from \MetricGpuSassBefore{} to \MetricGpuSassAfter{}, including reductions of 89\% in \texttt{ISETP} and 80\% in \texttt{MOV} (\Cref{fig:gpu_prmt}(b)). This raises single-layer projection throughput by 20--49\% on RTX~5090.

\subsection{End-to-End Inference Under a Shared Runtime}
\label{sec:gpu_e2e_design}

We benchmark five quantized \gls{simt} kernels with identical online block-32 A8 quantization against a \BF{} cuBLAS reference (with \BF{} weights and activations) on Ada Lovelace RTX~4090 (\texttt{sm\_89}) and Blackwell RTX~5090 (\texttt{sm\_120}). Ada lacks native FP4 Tensor Cores, whereas Blackwell adds FP4 matrix instructions (such as W4A4). Keeping A8 fixed across the five quantized kernels isolates weight-format decoding in software, and \Cref{sec:hardware} compares dedicated logic at equal throughput.

The split-plane baselines use most of the available bandwidth for large projections. Measured copy peaks are \MetricAdaCopy{} and \MetricBlackCopy{}~GB/s on RTX~4090 and RTX~5090. For a $28672\times8192$ projection on RTX~5090, the effective weight bandwidth of \MXFP{} and \NVFP{} reaches \MetricCopyOne{}\% of copy peak at $B{=}1$ and \MetricCopyFour{}\% at $B{=}4$. We divide logical weight traffic by kernel time, excluding A8 encoding.

All six backends share \BF{} embeddings, RMSNorm, rotary position embeddings, static \gls{kv} caches and CUDA Graph capture. Replacing masked attention with a Split-K \gls{gqa} kernel compatible with CUDA Graph capture~\cite{dao2023flashdecoding,dao2024flashattention2} cuts attention time from 7.69--8.73~ms to 0.66--0.69~ms on Qwen2.5-7B and Llama-3.1-8B at $B{=}1,L{=}4096$, exposing projection weight traffic.

Each quantized backend uses a layout-specific CUDA kernel with zero register spills and includes the identical online BF16-to-INT8 activation quantizer inside the timed CUDA Graph. \MXFP{} and \NVFP{} use split scale/nibble planes for coalesced 32-bit loads with \texttt{PRMT} and \texttt{\_\_dp4a}. \IQS{} cooperatively preloads its 2~KiB grid table into \texttt{\_\_shared\_\_} via vectorized \texttt{uint4} loads at \gls{cta} launch to avoid constant-cache serialization. Both \IQS{} and \QThreeK{} feed \texttt{\_\_dp4a}, the former through \texttt{LDS} lookups and the latter by unpacking 110-byte superblocks. CUDA Graph execution produces identical token sequences as eager execution across all quantized backends.

On RTX~5090, every backend, including \BF{}, exhibits a platform-level bimodal latency transition of $\approx 14.8~\mu\text{s}$/layer (0.414~ms on 28-layer Qwen2.5-7B and 0.472~ms on 32-layer Llama-3.1-8B) even with steady observed clock frequencies. Across the 48 RTX~5090 entries in \Cref{tab:gpu_e2e}, 31 remained stably in the high-latency state during the initial three-run evaluation (steady 2,902/13,801~MHz) and are reported using the median step latency pooled across three runs. Another 13 entries exhibited bimodal latency ($\sigma \ge 0.09$~ms among the 44 initially characterized entries) and are reported at 95th-percentile latency. The remaining four entries stayed in the low-latency state initially and were re-measured with extended warmup, reporting the median of high-latency per-run medians. During those repeat trials, clocks were recorded at 2,752/13,801~MHz for Qwen \ChiralThree{} ($B{=}4,L{=}1024$), 2,797/13,801~MHz for Llama \MXFP{} ($B{=}4,L{=}1024$), and 2,677--2,820/13,801~MHz across both Qwen configurations without per-run timestamps (covering Qwen \ChiralThree{} $B{=}1,L{=}128$); clock logs were unavailable for the repeated Llama \BF{} ($B{=}1,L{=}4096$) trial.

\Cref{tab:gpu_e2e} marks all three measurement classes and lists the high-latency repeat counts and medians pooled over all steps for the re-measured entries, whereas separate RTX~5090 $B{=}8$ experiments (\Cref{sec:eval_gpu}) report the median step latency pooled across three runs. RTX~4090 shows no bimodal transition, with at most \MetricAdaSpread{}~ms spread across three independent runs.

\begin{figure*}[!t]
\centering
\includegraphics[width=\textwidth]{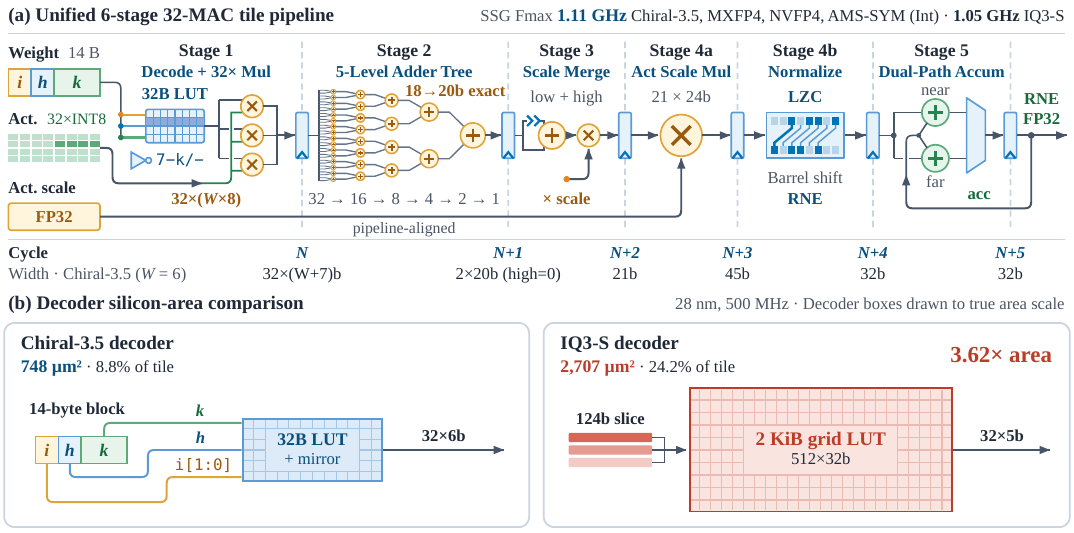}
\caption{Unified six-stage tile. (a)~The pipeline registers signed products at cycle $N$ and returns the FP32 sum at $N{+}5$; Stage~2 carries the exact $(W{+}12)$-bit sum (18~bits for \ChiralThree{}, $W{=}6$) in the unified 20-bit reduction port. (b)~Decoder areas at 28~nm and 500~MHz are drawn to scale and exclude multipliers (with eight independent 9-bit lookups per cycle and shared super-scale distribution for \IQS{}).}
\label{fig:hw_microarch}
\end{figure*}

\subsection{Unpacking and Shared-Memory Costs on GPUs}
\label{sec:gpu_limits}

Extracting 3-bit indices from 14-byte blocks consumes scalar shifts, masks and byte merges. At high memory bandwidth these instructions can offset the 17.6--22.2\% reduction in weight traffic relative to four-bit formats. A second cost arises when the lookup table resides in shared memory.

On RTX~4090, the largest measured stall difference comes from long-scoreboard waits for L1TEX data. At $B{=}4$ on the FFN up projection, Nsight Compute (\texttt{ncu}) reports \MetricWaitIQ{}\% for \IQS{} versus \MetricWaitChiral{}\% for \ChiralThree{}. \ChiralThree{} uses no shared memory and incurs neither shared-load bank conflicts nor barrier stalls. \IQS{} incurs \MetricConflicts{} million shared-load conflicts per projection. Barrier stalls span \MetricUpBarrier{}\% on the FFN up projection and \MetricDownBarrier{}\% on the FFN down projection across batches.

Two controls separate bank conflicts from lookup latency. Broadcasting one index per warp eliminates conflicts but changes decoded values, so we use this control only for timing. At $B{=}4$, the latency of each projection changes by about $1~\mu$s on RTX~4090 and $0~\mu$s on RTX~5090. Moving the \IQS{} table to global memory preserves outputs and slows the FFN down projection by \MetricGlobalPenalty{}\%. Memory dependencies dominate the measured stalls even when shared storage saves time.

A \gls{gpu} can accommodate the 2~KiB grid in over 100~KiB of shared memory per \gls{sm}. In a dedicated array each tile pays for its own decoder but extracts fields by fixed wiring.

\section{Dedicated Hardware Microarchitecture and System-Level Modeling}
\label{sec:hardware}

\subsection{Unified 5-Tile Interface and 6-Stage 32-MAC Pipeline}
\label{sec:hw_pipeline}

All five tiles (\ChiralThree{}, \IQS{}, \AMSSymI{}, \MXFP{} and \NVFP{}) accept a 32-weight block, 32 signed INT8 activations and an FP32 activation scale each cycle. For inputs registered at cycle $N$, the running sum is available at $N{+}5$ (\Cref{fig:hw_microarch}(a)).

\begin{itemize}
\item \textbf{Stage~1 (Decode and Lane Multiplication):} Hardwired bit slices extract the indices from each 112-bit \ChiralThree{} block. The scale residue selects a table, and the mirror bit controls index inversion and negation. Each of the 32 lanes multiplies a decoded $W$-bit two's-complement weight by its signed 8-bit activation. At cycle $N$, the reset-free product register bank captures all 32 products. The symmetric magnitude range excludes $-2^{W-1}$, so $W{+}7$ signed bits suffice per product even for activation $-128$.
\item \textbf{Stage~2 (Signed Reduction):} A balanced five-level adder tree widens by one bit per level, producing the exact $(W{+}12)$-bit block sum (18~bits for \ChiralThree{} at $W{=}6$), sign-extended into the unified 20-bit low-half register at $N{+}1$ while the high-half register holds zero. For \NVFP{}, the tree stops after four levels and registers two 16-lane sums separately in the low- and high-half registers to preserve independent scales.
\item \textbf{Stage~3 (Local Scale Merge):} Applying the format-specific scales in \Cref{tab:formats} to the low- and high-half sums yields an exact integer dot-product magnitude and exponent at $N{+}2$.
\item \textbf{Stage~4a and Stage~4b (Activation Scale Multiplication and Normalization):} Stage~4a multiplies the block magnitude by the 24-bit FP32 activation mantissa (yielding a 45-bit product for \ChiralThree{} at $N{+}3$). Stage~4b uses a \gls{lzc} for normalization and finite-saturating \gls{rne} rounding into a 32-bit FP32 block term at $N{+}4$.
\item \textbf{Stage~5 (Dual-Path FP32 Accumulator):} A near/far adder accumulates one term per cycle with bit-exact FP32 \gls{rne} under finite saturation. In both packing and accumulation, overflow saturates to the largest finite IEEE-754 FP32 value ($\pm$\texttt{0x7f7fffff}) and exact zero becomes $+0.0$. Upstream logic flags nonfinite inputs as invalid instead of propagating NaNs or infinities.
\end{itemize}

We divide tile area into three components (\Cref{fig:hw_microarch}(a)): Decoder extracts integers, scales, and validity flags; Mul.\ \& Tree covers lane multipliers, product registers, the reduction tree, and pipeline registers for control and scales; and Accum.\ covers scaling, normalization, and dual-path FP32 accumulation in Stages~3--5.

Dual-scale alignment makes the \NVFP{} accumulator 63.1\% larger than the \MXFP{} accumulator at 500~MHz. Each signed 16-bit half-block dot product is multiplied by a 4-bit E4M3FN significand. The two 20-bit products are extended to 34 bits and shifted left by $\max(e_{\rm local}-1,0)$ to align them in units of $2^{-10}$. Their 36-bit sum yields a 34-bit magnitude, which the 24-bit activation significand expands to a 58-bit product. The normalization stage applies a single \gls{rne} rounding step before a separately rounded FP32 accumulation, whereas \MXFP{} uses one shared exponent and a 40-bit product.

\subsection{Decoder Area and Multiplier Width}
\label{sec:hw_tradeoffs}

At nearly equal weight traffic, the \IQS{} decoder occupies \MetricDecRatioIQS{}$\times$ the area of the \ChiralThree{} decoder (24.2\% versus 8.8\% of tile area, \Cref{fig:hw_microarch}(b)). Each \ChiralThree{} lane uses a five-input lookup with one mode bit shared across lanes, followed by conditional negation. Each group of four \IQS{} lanes needs an independent 9-bit lookup into a 512-entry grid.

The \IQS{} tile needs eight independent 9-bit addresses in every cycle to feed all 32 lanes. A single ROM with one or two ports would take eight or four cycles to supply the same values. The \gls{rtl} omits the constant upper nibble of each odd magnitude $\{1,3,\ldots,15\}$, leaving \MetricLookupArea{}~$\mu\mathrm{m}^2$ per lookup (\MetricAreaFiveIQSDec{}~$\mu\mathrm{m}^2$ total at 500~MHz).

CACTI~7 models eight single-port 1~KiB ($512\times16$-bit) uniform-cache-access \gls{sram} banks. They occupy \MetricSmallArea{}~$\mu\mathrm{m}^2$ in 22~nm and \MetricLargeArea{}~$\mu\mathrm{m}^2$ in 32~nm (\MetricSmallRatio{}$\times$ and \MetricLargeRatio{}$\times$ the synthesized area). Eight reads cost \MetricReadEnergy{}~pJ per cycle plus \MetricReadLeak{}~mW leakage. Area ratios rise to \MetricFullRatio{}$\times$ for eight 2~KiB banks and \MetricPortRatio{}$\times$ for one eight-read-port 2~KiB bank.

Uniform lane-wise retiming balances Stage~1 and Stage~2 across all five tiles at both clock targets (500~MHz and 1~GHz). Registering each $W{+}7$-bit signed product at the first boundary replaces separate $W$-bit weight and 8-bit activation registers. This saves one flip-flop per lane (32 flip-flops per tile) while combining decoding and multiplication on one Stage-1 timing path. The decoded width is $W{=}6$ for \ChiralThree{}, 5 for \MXFP{}, \NVFP{}, and \IQS{}, and 7 for \AMSSymI{}. At the shortest passing period, the worst path runs from the weight input to a product register for \ChiralThree{}, \MXFP{}, and \IQS{}, but through scale multiplication for \NVFP{} and \AMSSymI{}.

\subsection{Bit-Exact Verification and Pre-Layout EDA}
\label{sec:eda_flow}

Bit-exact verification covers the software reference, the standalone adder, and the complete pipelines. We check C++/CUDA arithmetic against an arbitrary-precision rational reference. The standalone FP32 adder matched an exact integer oracle on 133,562 directed and edge-case additions across IEEE special-value and tile finite-saturation modes. Verilator and Icarus Verilog each replayed 8,397 input blocks across the five tiles with zero cycle-accurate mismatches. The testbenches checked outputs five cycles after each valid input. The 6,797 stress cases included 835 blocks expected to raise the invalid-input flag, and each tile also processed 192 Whisper blocks and 128 Gaussian blocks.

We synthesize all five tiles with Synopsys Design Compiler (\texttt{compile\_ultra}) using the same commercial 28~nm standard-cell library. Synthesis and PrimeTime setup \gls{sta} target the slow corner (SSG, 0.81~V, 125$^\circ$C) with 0.100~ns clock uncertainty, 0.200~ns I/O delays and zero wire load. We preserve only the decoder, datapath and accumulator boundaries to allow optimization within each block. All 30 VCS TT-\gls{sdf} gate-level simulations (three vector sets $\times$ five tiles $\times$ two clocks at 0.90~V, 25$^\circ$C) matched the reference with zero timing violations.

We capture steady-state switching activity across the full pipeline at 25$^\circ$C in two \gls{vcd} windows and apply the 25$^\circ$C switching traces to both the 25$^\circ$C and 85$^\circ$C power libraries. The 187-cycle \emph{Whisper} trace covers three heavy-tailed projections (QKV, FFN-up and post-GELU FFN-down) from a simplified single-layer forward pass with Whisper-Base weights and 64 randomly sampled token embeddings. The 123-cycle \emph{Gaussian} trace combines synthetic Gaussian inputs with outliers. All 40 PrimeTime~PX gate-level power reports achieve 100.00\% activity annotation, giving $e_{\text{comp}} = P_{\text{total}} T_{\text{clk}} / 32$.

Qwen2.5-7B projection blocks yield switching densities close to those of the Whisper trace. Verilator replay of the attention query, FFN up, and post-SiLU FFN down projections gives zero mismatches across five tiles (192 blocks, 187 steady cycles). Absolute full-tile toggle differences span \MetricToggleGap{}~\gls{pp}, from \MetricToggleQwen{}\% versus \MetricToggleWhisper{}\% for \ChiralThree{} to $+0.52$~\gls{pp} for \IQS{}.

Our primary operating point is 500~MHz. At 1~GHz, SSG setup slack ranged from 0.0000 to 0.0001~ns (with 0.100~ns clock uncertainty and zero wire load). Resynthesizing at each target period in 0.05~ns steps gave minimum passing periods of 0.90~ns (1,111.1~MHz) for four tiles and 0.95~ns (1,052.6~MHz) for \IQS{}; these resynthesized netlists have larger area than the 1~GHz netlists (\Cref{tab:28nm_ppa}(c)). With ideal clocks and 0.100~ns hold uncertainty, static pre-layout hold margins range from $-0.0761$ to $-0.0423$~ns across both clock targets, requiring hold buffering during clock-tree synthesis and place-and-route; dynamic TT-\gls{sdf} gate-level simulations pass with zero timing violations.

\begin{table*}[!t]
\centering
\caption{\small WikiText-2 Perplexity and Four-Task Zero-Shot Accuracy With Block-32 A8 Activations}
\label{tab:llm_accuracy}
\footnotesize
\setlength{\tabcolsep}{4.5pt}
\begin{tabular*}{\textwidth}{@{\extracolsep{\fill}}lccccccccc@{}}
\toprule
 & & \multicolumn{4}{c}{WikiText-2 PPL ($\downarrow$ better)} & \multicolumn{3}{c}{4-Task Zero-Shot Mean (\%, $\uparrow$ better)} & 14B $\Delta$ vs. \\
\cmidrule(lr){3-6}\cmidrule(lr){7-9}
Format & \bpw & Qwen-1.5B & Qwen-7B & Llama-8B & Qwen-14B & Qwen-7B & Llama-8B & Qwen-14B & \ChiralThree{} (pp) \\
\midrule
\BF{} (ref.) & 16.00 & \MetricPPLOneFiveBF & \MetricPPLSevenBF & \MetricPPLEightBF & \MetricPPLFourteenBF & \MetricZSSevenBF & \MetricZSEightBF & \MetricZSFourteenBF & $+0.08$ \\
\midrule
\NVFP{} & 4.50 & \MetricPPLOneFiveNVFP & \MetricPPLSevenNVFP & \MetricPPLEightNVFP & \MetricPPLFourteenNVFP & \MetricZSSevenNVFP & \MetricZSEightNVFP & \MetricZSFourteenNVFP & $-0.21$ \\
\MXFP{} & 4.25 & \MetricPPLOneFiveMXFP & \MetricPPLSevenMXFP & \MetricPPLEightMXFP & \MetricPPLFourteenMXFP & \MetricZSSevenMXFP & \MetricZSEightMXFP & \MetricZSFourteenMXFP & $+0.15$ \\
\midrule
\textbf{\ChiralThree{} (Ours)} & \textbf{3.50} & \textbf{\MetricPPLOneFiveChiral} & \textbf{\MetricPPLSevenChiral} & \textbf{\MetricPPLEightChiral} & \textbf{\MetricPPLFourteenChiral} & \textbf{\MetricZSSevenChiral} & \textbf{\MetricZSEightChiral} & \textbf{\MetricZSFourteenChiral} & \textbf{---} \\
\AMSSymI{} & 3.50 & ---$^\dagger$ & \MetricPPLSevenInt{} & \MetricPPLEightInt{} & \MetricPPLFourteenInt{} & \MetricZSSevenInt{} & \MetricZSEightInt{} & \MetricZSFourteenInt{} & $-0.28$ \\
\AMSSymI{} (wt.) & 3.50 & ---$^\dagger$ & \MetricPPLSevenIntImp{} & \MetricPPLEightIntImp{} & \MetricPPLFourteenIntImp{} & \MetricZSSevenIntImp{} & \MetricZSEightIntImp{} & \MetricZSFourteenIntImp{} & $+0.64$ \\
\AMSSymE{} & 3.50 & \MetricPPLOneFiveAMS & \MetricPPLSevenAMS & \MetricPPLEightAMS & \MetricPPLFourteenAMS & \MetricZSSevenAMS & \MetricZSEightAMS & \MetricZSFourteenAMS & $-0.28$ \\
\IQS{} & 3.44 & \MetricPPLOneFiveIQS & \MetricPPLSevenIQS & \MetricPPLEightIQS & \MetricPPLFourteenIQS & \MetricZSSevenIQS & \MetricZSEightIQS & \MetricZSFourteenIQS & $\mathbf{-1.18}^{*}$ \\
\QThreeK{} & 3.44 & \MetricPPLOneFiveQThreeK & \MetricPPLSevenQThreeK & \MetricPPLEightQThreeK & \MetricPPLFourteenQThreeK & \MetricZSSevenQThreeK & \MetricZSEightQThreeK & \MetricZSFourteenQThreeK & $-0.11$ \\
\bottomrule
\end{tabular*}
\par\vspace{2pt}
\raggedright\footnotesize
$^\dagger$Qwen-1.5B was not evaluated in this comparison of \AMSSymI{}, which covered only 7B, 8B and 14B. The integer rows use uniform weighting or diagonal importance weighting (wt.). All formats, including the \BF{} weight reference, use block-32 A8 activations. \ChiralThree{} searches up to 11 scales per block with diagonal importance, while \MXFP{} and \NVFP{} use standard round-to-nearest (RTN) without weighted search. The last column compares each 14B zero-shot mean with that of \ChiralThree{} using unrounded means; \ChiralThree{} uses the same $W{=}6$ table on all four models. $^{*}$The paired 95\% CI excludes zero.
\end{table*}

\subsection{System-Level NPU Simulation Methodology}
\label{sec:sys_model}

We combine 28~nm tile \gls{ppa} with CACTI~7 models of banked \gls{sram}~\cite{balasubramonian2017cacti7} and cycle-accurate simulation of \gls{dram}. Ramulator~2.1 (extending Ramulator~2.0~\cite{luo2024ramulator2}) generates command traces for DDR4-3200 ($2{\times}64$-bit, 51.2~GB/s peak), LPDDR5-6400 ($8{\times}16$-bit, 102.4~GB/s), and HBM2E-3200 ($2{\times}8{\times}2{\times}64$-bit, 819.2~GB/s). We replay these traces in DRAMPower~v6.3.1 (extending DRAMPower~5~\cite{steiner2025drampower}) with corrections to HBM2 refresh current and stacked-bank accounting.

\textbf{Tile, \acrshort{sram}, and \acrshort{dram} Coupling.}
The system model covers the seven attention and feedforward projections and the \BF{} \gls{kv} cache, excluding the \BF{} output head. The array distributes $M$ \glspl{mac} per token across $N$ tiles and reads each weight once per batch of $B$ sequences. Each sequence reads $L$ positions and writes one new position in the \BF{} \gls{kv} cache. For $n_{\text{kv}}$ elements per position, the total number of bytes transferred per batch is
\[
D = M{\cdot}\text{\bpw}/8 + 2B(L{+}1)n_{\text{kv}}.
\]
Double buffering overlaps the computation of each projection with transfers of weights and \BF{} \gls{kv} data. For a model with $N_{\text{layer}}$ layers, we project steady-state throughput as $1/T_{\text{tok}}$ with
\[
T_{\text{tok}} = N_{\text{layer}}\max(t_{\text{comp}}, t_{\text{mem}})/B.
\]
The per-layer compute time $t_{\text{comp}}$ includes five drain cycles per projection. The transfer time $t_{\text{mem}}$ depends on simulated effective bandwidth (667.6, 95.5, and 48.8~GB/s for HBM2E, LPDDR5, and DDR4). Energy per token for the seven projections and \gls{kv} traffic sums six terms,
\begin{equation}
\label{eq:sys_energy}
E_{\text{tok}} = E_{\text{comp}}^{\text{dyn}} + E_{\text{arr}}^{\text{leak}} + E_{\text{sram}} + E_{\text{dram}}^{\text{dyn}} + E_{\text{dram}}^{\text{bg}} + E_{\text{shared}},
\end{equation}
where $E_{\text{comp}}^{\text{dyn}} = \alpha M P_{\text{dyn}} T_{\text{clk}}/32$ ($\alpha \in \{1.0,1.2,1.4\}$ for routing and clock sensitivity) and $E_{\text{arr}}^{\text{leak}} = N P_{\text{leak}} T_{\text{tok}}$ includes stalls. At $L{=}1024$, A8 quantization, RMSNorm, RoPE, SwiGLU, and attention contribute $E_{\text{shared}}$ of \MetricSysEngChiralOther{}, 0.27, and 0.51~mJ/token for 7B, 8B, and 14B, respectively.

\begin{table*}[!t]
\centering
\caption{\small Index Width and Online Block-128 Hadamard Rotation on Qwen2.5-7B and Weight Switching Across Models With Block-32 A8}
\label{tab:ablations}
\footnotesize
\setlength{\tabcolsep}{4.8pt}
\begin{tabular*}{\textwidth}{@{\extracolsep{\fill}}lccccccccc@{}}
\toprule
Configuration & \bpw & Rot. & PPL ($\downarrow$) & ARC-E & ARC-C & WinoG. & BoolQ & Mean (\%) & Paired $\Delta$ Mean [95\% CI] (pp) \\
\midrule
\multicolumn{10}{@{}l}{\textit{(a) \Chiral{} family bit-width scaling (unrotated, identical diagonal importance, paired vs. \ChiralThree{}):}} \\
\ChiralTwo{} & 2.50 & $\mathbf{I}$ & \MetricPPLSevenChiralTwo & 73.27 & 46.50 & 68.90 & 81.77 & \MetricZSSevenChiralTwo & $-3.62$ $[-4.61, -2.63]$ \\
\textbf{\ChiralThree{}} & \textbf{3.50} & $\mathbf{I}$ & \textbf{\MetricPPLSevenChiral} & \textbf{77.48} & \textbf{50.85} & \textbf{72.93} & \textbf{83.67} & \textbf{\MetricZSSevenChiral} & \textbf{Ref.} \\
\ChiralFour{} & 4.50 & $\mathbf{I}$ & \MetricPPLSevenChiralFour & 75.17 & 50.51 & 72.61 & 84.34 & \MetricZSSevenChiralFour & $-0.57$ $[-1.35, +0.20]$ \\
\midrule
\multicolumn{10}{@{}l}{\textit{(b) Online $\Hrot$ Hadamard rotation across six quantized formats and \BF{} (paired vs. unrotated same-format A8):}} \\
\BF{} (ref.) & 16.00 & $\Hrot$ & \MetricPPLSevenRotBF & 77.53 & 51.19 & 72.85 & 85.17 & \MetricZSSevenRotBF & $-0.15$ $[-0.45, +0.15]$ \\
\textbf{\ChiralThree{} (Ours)} & \textbf{3.50} & $\Hrot$ & \textbf{\MetricPPLSevenRotChiral} & \textbf{77.06} & \textbf{52.82} & \textbf{72.30} & \textbf{84.37} & \textbf{\MetricZSSevenRotChiral} & $+0.40$ $[-0.42, +1.23]$ \\
\MXFP{} & 4.25 & $\Hrot$ & \MetricPPLSevenRotMXFP & 79.12 & 52.47 & 70.32 & 84.46 & \MetricZSSevenRotMXFP & $+0.94$ $[+0.05, +1.83]$ \\
\AMSSymE{} & 3.50 & $\Hrot$ & \MetricPPLSevenRotAMS & 76.09 & 51.62 & 71.51 & 83.58 & \MetricZSSevenRotAMS & $-0.16$ $[-1.06, +0.75]$ \\
\NVFP{} & 4.50 & $\Hrot$ & \MetricPPLSevenRotNVFP & 75.21 & 49.40 & 71.59 & 83.58 & \MetricZSSevenRotNVFP & $-1.48$ $[-2.29, -0.68]$ \\
\QThreeK{} & 3.44 & $\Hrot$ & \MetricPPLSevenRotQThreeK & 76.35 & 52.39 & 71.35 & 79.17 & \MetricZSSevenRotQThreeK & $-0.24$ $[-1.21, +0.72]$ \\
\IQS{} & 3.44 & $\Hrot$ & \MetricPPLSevenRotIQS & 77.40 & 50.26 & 67.88 & 83.00 & \MetricZSSevenRotIQS & $-0.86$ $[-1.78, +0.06]$ \\
\midrule
\end{tabular*}
\begin{tabular*}{\textwidth}{@{\extracolsep{\fill}}lccccc@{}}
\multicolumn{6}{c}{(c) Weight blocks selecting the zero mode and effect of disabling it (Regular-Only minus \ChiralThree{})} \\
Model & Hit (\%) & Regular-Only PPL & \ChiralThree{} PPL & $\Delta$PPL [95\% CI] & $\Delta$ Mean [95\% CI] (pp) \\
\midrule
Qwen-7B & \MetricHitSeven{} & \MetricRegularSeven{} & \MetricPPLSevenChiral & \MetricRegularDiffSeven{} & \MetricRegularMeanSeven{} \\
Llama-8B & \MetricHitEight{} & \MetricRegularEight{} & \MetricPPLEightChiral & \MetricRegularDiffEight{} & \MetricRegularMeanEight{} \\
Qwen-14B & \MetricHitFourteen{} & \MetricRegularFourteen{} & \MetricPPLFourteenChiral & \MetricRegularDiffFourteen{} & \MetricRegularMeanFourteen{} \\
\bottomrule
\end{tabular*}
\par\vspace{2pt}
\raggedright\footnotesize
$\mathbf{I}$ denotes no rotation. With online $\Hrot$ rotation enabled, \ChiralThree{}, \IQS{}, and \QThreeK{} recompute the importance of each rotated input channel as $\mathbb{E}[(X\Hrot^\top)^2]$. Paired differences are significant when the 95\% CI excludes zero. Panel (c) evaluates accuracy only; the 16~B Regular-Only table was not synthesized separately at 28~nm.
\end{table*}

Striped 4~KiB weight and 16~KiB activation banks keep \gls{sram} latency below 1~ns across the evaluated capacities. CACTI~7 models 512-bit single-port accesses at 22/32~nm and 300/360~K. The default double buffers reserve 1~MiB to weights and 512~KiB to activations and partial sums, with 128 weight banks and 16 activation banks per half. Dynamic energy counts accessed stripes, while leakage covers the full buffers. An 8-bit scale proxy per 32 elements brings A8 storage to 8.25 bits per activation. The \gls{rtl} accepts an FP32 activation scale with the \NVFP{} global scale folded in upstream.

Each \gls{dram} trace contains the number of transactions that peak bandwidth supports over $16\,t_{\mathrm{REFI}}$. Ramulator uses FR-FCFS scheduling, open pages, all-bank refresh, contiguous weights, and separate upper rows for \gls{kv} data. We use proxy currents and interface loads with JEDEC timings, scaling HBM2 to 3.2~Gbps/pin. Bandwidth and energy differ by less than 0.4\% from full-layer simulations on all three tiers.

\textbf{Batch-Size Crossover.}
Let $\Delta w=\text{\bpw}^{\text{ref}}-\text{\bpw}^{\text{Chiral}}>0$. Neglecting stall leakage and batch-amortized \gls{sram} write energy, a higher-bit-width reference with lower compute energy ($\Delta c_{\text{dyn}}/\Delta w > s_r$) overtakes \ChiralThree{} in total energy near batch size
\begin{equation}
\label{eq:crossovers}
B^{*} \approx \frac{d_{\text{eff}}}{\Delta c_{\text{dyn}}/\Delta w - s_r}.
\end{equation}
Here $d_{\text{eff}}$ is effective \gls{dram} energy per bit, $\Delta c_{\text{dyn}}$ is the dynamic compute energy per MAC of \ChiralThree{} minus that of the reference, and $s_r$ is \gls{sram} read energy per bit. CACTI~7 gives $s_r=0.0122$--$0.0235$~pJ/bit, so the denominator remains close to $\Delta c_{\text{dyn}}/\Delta w$; reported $B^*$ values in \Cref{sec:eval_system} take the first sign change in the full discrete batch evaluation over $B=1\text{--}64$. On high-bandwidth tiers, the crossover with \MXFP{} occurs within $B\le64$.

\section{Experimental Evaluation}
\label{sec:eval}

\subsection{Experimental Setup}
\label{sec:eval_setup}

\textbf{LLM Accuracy Protocol.}
We evaluate four open-weight models across two architectures: Qwen2.5-1.5B, Qwen2.5-7B, Qwen2.5-14B~\cite{qwen2024qwen25}, and Meta-Llama-3.1-8B~\cite{grattafiori2024llama3}. Every attention and feedforward linear projection (query, key, value, output, gate, up, and down) is quantized from \BF{} weights while embeddings, norms, biases, and output heads remain \BF{}. For accuracy evaluation, every format, including the \BF{} weight reference, uses online symmetric block-32 INT8 activation quantization (A8). We dequantize weights and activations for \BF{} forward passes, including the online block-128 Hadamard rotation ($\Hrot$) study. WikiText-2~\cite{merity2017wikitext} perplexity is evaluated over 584 non-overlapping 512-token windows for Qwen models (564 for Llama-3.1-8B) with FP64 loss accumulation.

Zero-shot accuracy averages four benchmarks across 8,085 questions (23,262 scored candidates): ARC-Easy (2,376) and ARC-Challenge (1,172)~\cite{clark2018arc} with character-length normalization, and WinoGrande (1,267)~\cite{sakaguchi2020winogrande} and BoolQ (3,270)~\cite{clark2019boolq} with raw log-likelihood. Diagonal importance $\mathbb{E}[x_j^2]$ is calibrated on 4,096 WikiText-2 training tokens for importance-aware formats (\Chiral{}, \IQS{}, \QThreeK{} and weighted \AMSSymI{}). Paired 95\% \glspl{ci} use per-task paired sample variances ($\pm 1.96\,\mathrm{SE}$) for zero-shot accuracy and 10,000 paired block-bootstrap resamples for perplexity (Qwen: $73\times8$ windows, Llama-3.1-8B: $94\times6$, seed 20261217).

\begin{figure*}[!t]
\centering
\includegraphics[width=\textwidth]{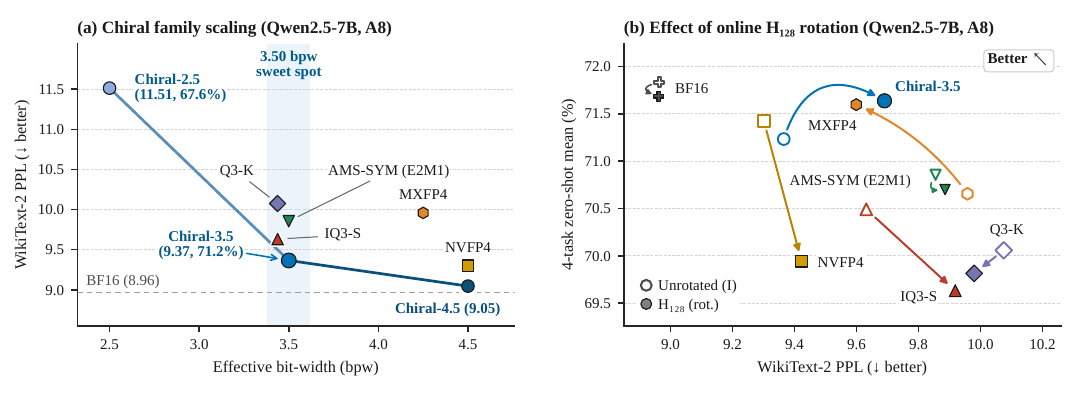}
\caption{Qwen2.5-7B with block-32 A8. (a)~Perplexity across index widths. (b)~Arrows link each unrotated format (open) to its online $\Hrot$ result (filled).}
\label{fig:ablations}
\end{figure*}

\textbf{GPU and Commercial 28~nm Setups.}
We benchmark Qwen2.5-7B and Llama-3.1-8B on GeForce RTX~4090 (24~GiB GDDR6X) and RTX~5090 (32~GiB GDDR7) under the shared runtime of \Cref{sec:gpu_e2e_design}, and evaluate all five 28~nm tiles across both clock targets and power traces from \Cref{sec:eda_flow}.

\textbf{System-Level NPU Simulation Setup.}
Following \Cref{sec:sys_model}, we simulate a 256-tile \gls{npu} with 1.5~MiB of double buffers and peak rates of 8.192~TOPS at 500~MHz and 16.384~TOPS at 1~GHz. We evaluate Qwen2.5-7B ($6.525 \times 10^9$ projection \glspl{mac}/token), Llama-3.1-8B, and Qwen2.5-14B at $L \in \{128, 1024, 4096\}$ and $B = 1\text{--}64$. The default is Qwen2.5-7B at $L{=}1024$, 500~MHz, TT 25$^\circ$C, Whisper activity, $\alpha{=}1$, and HBM2E-3200. We evaluate 22/32~nm CACTI~7 \gls{sram} models and all three memory tiers.

\subsection{LLM Accuracy Across Model Families and Scales}
\label{sec:eval_llm}

With one fixed W6 table and model-specific diagonal importance weights, \ChiralThree{} closes 17.2--39.8\% of the perplexity gap between \IQS{} and \BF{} across all four models (\Cref{tab:llm_accuracy}; \AMSSymI{} is evaluated on 7B--14B). Only \NVFP{} achieves lower perplexity among the quantized formats in this comparison. Running all 196 Qwen2.5-7B projections through the compiled CUDA \texttt{\_\_dp4a} decode kernel over the 584 windows yields \MetricRealPpl{} versus \MetricDequantPpl{} under \BF{}-dequantized evaluation (mean signed and absolute NLL differences of $\MetricSignedLoss{}$ and \MetricAbsLoss{}), confirming that dequantized evaluation closely tracks the benchmarked GPU kernel.

On Qwen2.5-14B, the paired block-bootstrap perplexity differences are $-0.247$ $[-0.275,-0.220]$ against \MXFP{} (510/584 windows won) and $-0.297$ $[-0.330,-0.265]$ against \IQS{} (519/584). Switching from unquantized \BF{} activations (A16) to block-32 A8 adds $\MetricPPLFourteenChiralADelta{}$ to the A16 perplexity of \MetricPPLFourteenChiralASixteen{}, compared with $+0.0028$ to $+0.0077$ across the other six configurations in our seven-format 14B A16 evaluation.

With identical diagonal weights, the perplexity advantage over the wider $W{=}7$ \AMSSymI{} persists. Paired differences on 7B, 8B and 14B are \MetricIntSeven{}, \MetricIntEight{} and \MetricIntFourteen{}. All three zero-shot intervals span zero. On Llama, keeping \ChiralThree{} importance-weighted and switching only \AMSSymI{} to uniform weighting widens the zero-shot gap to 4.24~\gls{pp}.

On Llama-3.1-8B, \ChiralThree{} shows the broadest set of statistically significant zero-shot gains (in \gls{pp}), leading \IQS{} by $+0.99$ $[+0.19,+1.78]$, \QThreeK{} by $+2.06$ $[+1.19,+2.94]$, \MXFP{} by $+2.72$ $[+1.86,+3.58]$ and \AMSSymE{} by $+3.11$ $[+2.25,+3.96]$. The interval against \NVFP{} includes zero ($+0.65$ $[-0.13,+1.44]$).

On Qwen2.5-14B, only the gain over \IQS{} excludes zero (\MetricZSFourteenVsIQS{} $[+0.34,+2.03]$~\gls{pp}). The four-task mean differs from \BF{}-W/A8 by $-0.08$~\gls{pp} (\MetricZSFourteenChiral{}\% vs.\ \MetricZSFourteenBF{}\%, paired 95\% \gls{ci} $[-0.82,+0.66]$~\gls{pp}), with no significant difference. For the 7B model, \ChiralThree{} shows no significant difference from \NVFP{} and gains $+1.17$ $[+0.28,+2.07]$~\gls{pp} over \QThreeK{}.

\begin{table*}[!t]
\centering
\caption{\small Calibration Transfer and Data-Free Encoding (WikiText-2 PPL and Four-Task Mean, Block-32 A8)}
\label{tab:calib}
\footnotesize
\begin{tabular*}{\textwidth}{@{\extracolsep{\fill}}lcccccc@{}}
\toprule
& \multicolumn{3}{c}{Qwen2.5-7B (584 windows)} & \multicolumn{3}{c}{Meta-Llama-3.1-8B (564 windows)} \\
\cmidrule(lr){2-4}\cmidrule(lr){5-7}
Format & PPL & Mean (\%) & $\Delta$PPL [95\% CI] & PPL & Mean (\%) & $\Delta$PPL [95\% CI] \\
\midrule\multicolumn{7}{c}{(a) C4 calibration (4,096 tokens, English validation split)} \\
\ChiralThree{}$^{\dagger}$ & \MetricTransferSevenChiralThreePPL{} & \MetricTransferSevenChiralThreeMean{} & \MetricTransferSevenChiralThreeDiff{} & \MetricTransferEightChiralThreePPL{} & \MetricTransferEightChiralThreeMean{} & \MetricTransferEightChiralThreeDiff{} \\
\IQS{} & \MetricTransferSevenIQSPPL{} & \MetricTransferSevenIQSMean{} & \MetricTransferSevenIQSDiff{} & \MetricTransferEightIQSPPL{} & \MetricTransferEightIQSMean{} & \MetricTransferEightIQSDiff{} \\
\QThreeK{} & \MetricTransferSevenQThreeKPPL{} & \MetricTransferSevenQThreeKMean{} & \MetricTransferSevenQThreeKDiff{} & \MetricTransferEightQThreeKPPL{} & \MetricTransferEightQThreeKMean{} & \MetricTransferEightQThreeKDiff{} \\
\AMSSymI{} & \MetricTransferSevenAMSSymIPPL{} & \MetricTransferSevenAMSSymIMean{} & \MetricTransferSevenAMSSymIDiff{} & \MetricTransferEightAMSSymIPPL{} & \MetricTransferEightAMSSymIMean{} & \MetricTransferEightAMSSymIDiff{} \\
\midrule\multicolumn{7}{c}{(b) Uncalibrated encoding (unit weights $w_j{=}1$, fixed RTN, or unweighted \texttt{llama.cpp})} \\
\ChiralThree{} ($w_j{=}1$)$^{\dagger}$ & \MetricFreeSevenChiralThreePPL{} & \MetricFreeSevenChiralThreeMean{} & \MetricFreeSevenChiralThreeDiff{} & \MetricFreeEightChiralThreePPL{} & \MetricFreeEightChiralThreeMean{} & \MetricFreeEightChiralThreeDiff{} \\
\MXFP{} RTN & \MetricFreeSevenMXFPPPL{} & \MetricFreeSevenMXFPMean{} & \MetricFreeSevenMXFPDiff{} & \MetricFreeEightMXFPPPL{} & \MetricFreeEightMXFPMean{} & \MetricFreeEightMXFPDiff{} \\
\NVFP{} RTN & \MetricFreeSevenNVFPPPL{} & \MetricFreeSevenNVFPMean{} & \MetricFreeSevenNVFPDiff{} & \MetricFreeEightNVFPPPL{} & \MetricFreeEightNVFPMean{} & \MetricFreeEightNVFPDiff{} \\
\IQS{} (unweighted) & \MetricFreeSevenIQSPPL{} & \MetricFreeSevenIQSMean{} & \MetricFreeSevenIQSDiff{} & \MetricFreeEightIQSPPL{} & \MetricFreeEightIQSMean{} & \MetricFreeEightIQSDiff{} \\
\QThreeK{} (unweighted) & \MetricFreeSevenQThreeKPPL{} & \MetricFreeSevenQThreeKMean{} & \MetricFreeSevenQThreeKDiff{} & \MetricFreeEightQThreeKPPL{} & \MetricFreeEightQThreeKMean{} & \MetricFreeEightQThreeKDiff{} \\
\AMSSymI{} ($w_j{=}1$) & \MetricFreeSevenAMSSymIPPL{} & \MetricFreeSevenAMSSymIMean{} & \MetricFreeSevenAMSSymIDiff{} & \MetricFreeEightAMSSymIPPL{} & \MetricFreeEightAMSSymIMean{} & \MetricFreeEightAMSSymIDiff{} \\
\bottomrule
\end{tabular*}
\par\vspace{2pt}
\raggedright\footnotesize
$^{\dagger}$\ChiralThree{} rows report panel PPL minus WikiText-2-calibrated \ChiralThree{} PPL in \Cref{tab:llm_accuracy} (smaller positive shift indicates better transfer). All other rows report \ChiralThree{} minus that baseline within the same panel (negative values favor \ChiralThree{}). All 95\% CIs use unified $73{\times}8$ (Qwen) and $94{\times}6$ (Llama) paired block-bootstrap resampling (10,000 resamples). In panel~(b), \ChiralThree{} and \AMSSymI{} use explicit uniform weighting ($w_j{=}1$), \IQS{} and \QThreeK{} invoke \texttt{llama.cpp}'s unweighted path (no importance matrix file, distinct from explicit unit weights $w_j{=}1$), and \MXFP{}/\NVFP{} use fixed RTN. Mean is four-task zero-shot accuracy.
\end{table*}

\subsection{Bit-Width, Rotation, and Switching Ablations}
\label{sec:eval_ablations}

\begin{table*}[!t]
\centering
\caption{\small End-to-End Autoregressive Decoding Throughput (tok/s) With CUDA Graph and Split-K GQA}
\label{tab:gpu_e2e}
\footnotesize
\setlength{\tabcolsep}{4.0pt}
\begin{tabular*}{\textwidth}{@{\extracolsep{\fill}}llcccccc@{}}
\toprule
\multicolumn{8}{c}{Ada RTX~4090 (\texttt{sm\_89}, no FP4 Tensor Cores)} \\
Model & Backend & $B{=}1, L{=}128$ & $B{=}1, L{=}1024$ & $B{=}4, L{=}1024$ & $B{=}8, L{=}1024$ & Weight VRAM (GiB) & $B{=}4$ vs. \BF{} \\
\midrule
\multirow{6}{*}{Qwen2.5-7B}
 & \BF{} (cuBLAS) & \MetricAdaSevenBFShort{} & \MetricAdaSevenBFLong{} & \MetricAdaSevenBFFour{} & \MetricAdaSevenBFEight{} & 14.185 & $1.00\times$ \\
 & \IQS{} & \MetricAdaSevenIQSShort{} & \MetricAdaSevenIQSLong{} & \MetricAdaSevenIQSFour{} & \MetricAdaSevenIQSEight{} & 4.642 & $2.27\times$ \\
 & \QThreeK{} & \MetricAdaSevenQThreeKShort{} & \MetricAdaSevenQThreeKLong{} & \MetricAdaSevenQThreeKFour{} & \MetricAdaSevenQThreeKEight{} & 4.642 & $2.19\times$ \\
 & \textbf{\ChiralThree{}} & \textbf{\MetricAdaSevenChiralThreeShort{}} & \textbf{\MetricAdaSevenChiralThreeLong{}} & \textbf{\MetricAdaSevenChiralThreeFour{}} & \textbf{\MetricAdaSevenChiralThreeEight{}} & \textbf{4.690} & \textbf{$2.26\times$} \\
 & \MXFP{} & \MetricAdaSevenMXFPShort{} & \MetricAdaSevenMXFPLong{} & \MetricAdaSevenMXFPFour{} & \MetricAdaSevenMXFPEight{} & 5.259 & $2.24\times$ \\
 & \NVFP{} & \MetricAdaSevenNVFPShort{} & \MetricAdaSevenNVFPLong{} & \MetricAdaSevenNVFPFour{} & \MetricAdaSevenNVFPEight{} & 5.449 & $2.13\times$ \\
\midrule
\multirow{6}{*}{Llama-3.1-8B}
 & \BF{} (cuBLAS) & \MetricAdaEightBFShort{} & \MetricAdaEightBFLong{} & \MetricAdaEightBFFour{} & \MetricAdaEightBFEight{} & 14.958 & $1.00\times$ \\
 & \IQS{} & \MetricAdaEightIQSShort{} & \MetricAdaEightIQSLong{} & \MetricAdaEightIQSFour{} & \MetricAdaEightIQSEight{} & 4.750 & $2.22\times$ \\
 & \QThreeK{} & \MetricAdaEightQThreeKShort{} & \MetricAdaEightQThreeKLong{} & \MetricAdaEightQThreeKFour{} & \MetricAdaEightQThreeKEight{} & 4.750 & $2.14\times$ \\
 & \textbf{\ChiralThree{}} & \textbf{\MetricAdaEightChiralThreeShort{}} & \textbf{\MetricAdaEightChiralThreeLong{}} & \textbf{\MetricAdaEightChiralThreeFour{}} & \textbf{\MetricAdaEightChiralThreeEight{}} & \textbf{4.801} & \textbf{$2.22\times$} \\
 & \MXFP{} & \MetricAdaEightMXFPShort{} & \MetricAdaEightMXFPLong{} & \MetricAdaEightMXFPFour{} & \MetricAdaEightMXFPEight{} & 5.411 & $2.23\times$ \\
 & \NVFP{} & \MetricAdaEightNVFPShort{} & \MetricAdaEightNVFPLong{} & \MetricAdaEightNVFPFour{} & \MetricAdaEightNVFPEight{} & 5.614 & $2.12\times$ \\
\midrule
\multicolumn{8}{c}{Blackwell RTX~5090 (\texttt{sm\_120}, high-latency regime; measurement statistic noted below)} \\
Model & Backend & $B{=}1, L{=}128$ & $B{=}1, L{=}1024$ & $B{=}1, L{=}4096$ & $B{=}4, L{=}1024$ & Weight VRAM (GiB) & $B{=}4$ vs. \BF{} \\
\midrule
\multirow{6}{*}{Qwen2.5-7B}
 & \BF{} (cuBLAS) & 91.62 & 89.70 & 85.90$^{\dagger}$ & 337.87 & 14.185 & $1.00\times$ \\
 & \IQS{} (SMEM) & 186.01 & 180.91$^{\dagger}$ & 172.76$^{\dagger}$ & 570.25 & 4.642 & $1.69\times$ \\
 & \QThreeK{} & 147.99 & 143.78$^{\dagger}$ & 139.37$^{\dagger}$ & 484.78 & 4.642 & $1.43\times$ \\
 & \textbf{\ChiralThree{} (Reg.)} & \textbf{\MetricBlackwellShort{}}$^{\ddagger}$ & \textbf{170.04} & \textbf{164.05} & \textbf{\MetricBlackwellBatch{}}$^{\ddagger}$ & \textbf{4.690} & $\mathbf{1.77\times}$ \\
 & \MXFP{} (Split-Plane) & 182.72 & 177.49$^{\dagger}$ & 170.19 & 600.12 & 5.259 & $1.78\times$ \\
 & \NVFP{} (Split-Plane) & 183.56 & 177.65 & 170.94$^{\dagger}$ & 594.64 & 5.449 & $1.76\times$ \\
\midrule
\multirow{6}{*}{Llama-3.1-8B}
 & \BF{} (cuBLAS) & 88.26 & 84.46 & \MetricBlackwellLong{}$^{\ddagger}$ & 316.24$^{\dagger}$ & 14.958 & $1.00\times$ \\
 & \IQS{} (SMEM) & 180.30 & 175.77$^{\dagger}$ & 164.21 & 535.11 & 4.750 & $1.69\times$ \\
 & \QThreeK{} & 142.19 & 139.21$^{\dagger}$ & 131.87 & 446.74 & 4.750 & $1.41\times$ \\
 & \textbf{\ChiralThree{} (Reg.)} & \textbf{172.53} & \textbf{168.34}$^{\dagger}$ & \textbf{157.63} & \textbf{560.36} & \textbf{4.801} & $\mathbf{1.77\times}$ \\
 & \MXFP{} (Split-Plane) & 176.43 & 172.14 & 161.50 & \MetricBlackwellMicro{}$^{\ddagger}$ & 5.411 & $1.80\times$ \\
 & \NVFP{} (Split-Plane) & 175.40$^{\dagger}$ & 172.87 & 162.03$^{\dagger}$ & 562.78 & 5.614 & $1.78\times$ \\
\bottomrule
\end{tabular*}
\par\vspace{2pt}
\raggedright\footnotesize
The \BF{} (cuBLAS) baseline keeps both weights and activations in \BF{}; all five quantized backends perform online block-32 A8 quantization inside the timed CUDA Graph with zero local or stack spills. Throughputs are computed as $1000B/\text{latency}$ from full-precision latency before rounding to two decimal places. On RTX~5090, unmarked entries (31/48) use the median step latency pooled across three initial runs (steady 2,902/13,801~MHz); $^{\dagger}$(13/48) report 95th-percentile latency from bimodal initial runs (2,902/13,801~MHz); $^{\ddagger}$(4/48) report the median of high-latency per-run medians from extended-warmup repeat trials, followed by repeat/initial medians pooled over all steps: Qwen \ChiralThree{} $B{=}1,L{=}128$ (2/7 high-latency runs; 2,677--2,820/13,801~MHz across both Qwen configurations, without per-run timestamps; 188.10/190.13~tok/s), Qwen \ChiralThree{} $B{=}4,L{=}1024$ (6/30 high-latency runs, 2,752/13,801~MHz; 639.21/639.84), Llama \BF{} $B{=}1,L{=}4096$ (3/24 high-latency runs, clock logs unavailable; 84.74/84.83), and Llama \MXFP{} $B{=}4,L{=}1024$ (1/24 high-latency run, 2,797/13,801~MHz; 609.88/609.10).

\vspace{1pt}
In RTX~5090 projection verification against \BF{}-rounded FP32 reference outputs, maximum relative $L_2$ error was $5.42\times10^{-8}$ for \NVFP{} and zero for the other four formats. In RTX~4090 small-batch query-projection verification ($19\times512$), all five formats matched exactly at $M\in\{1,4,8\}$; at $M{=}13$, \IQS{} differed on 1 of 247 outputs due to FP32 partial-sum reduction order and matched exactly when evaluated in kernel accumulation order.
\end{table*}

\textbf{Index width.}
On Qwen2.5-7B the third index bit yields the largest perplexity gain under identical diagonal weighting (\Cref{tab:ablations,fig:ablations}). A fourth bit brings no significant zero-shot gain over \ChiralThree{}. At equal storage, the paired perplexity difference between \ChiralFour{} and \NVFP{} is $-0.255$ $[-0.284,-0.229]$.

\textbf{Online $\Hrot$ Hadamard Rotation.}
Normalized randomized Walsh--Hadamard transforms~\cite{ashkboos2024quarot} applied to weights and activations reduce perplexity most for \MXFP{}. Its rotated perplexity still exceeds unrotated \ChiralThree{} by $+0.234$ $[+0.207,+0.261]$. Rotation raises perplexity by 0.325 for \ChiralThree{} and 0.287 for \IQS{} while shifting \BF{} by $-0.002$. Among rotated quantized formats, \ChiralThree{} leads in zero-shot accuracy with significant gains over \IQS{}, \QThreeK{} and \NVFP{} of 2.00, 1.82 and 1.69~\gls{pp}, respectively.

\textbf{Zero preservation and weight-side switching.} Restricting zero-containing blocks to $i\bmod4=0$ preserves every input zero in the single 512-token window of \Cref{sec:motivation} (10,616,832 blocks per tensor across 48 layers, containing one SwiGLU block with an exact zero and no such SiLU blocks); synthetic ReLU tests with 655,536 zeros confirm zero preservation directly (\Cref{sec:bimodal}).
In W3.5A8 inference, dense weight blocks also select this grid. The hit rate peaks in attention value projections (\MetricHitValue{}\% of blocks) and reaches \MetricHitDown{}\% in FFN down projections. As $\Hrot$ makes Qwen2.5-7B weights more Gaussian, the hit rate falls from \MetricHitSeven{}\% to \MetricHitRot{}\%. Disabling switching raises perplexity significantly on both Qwen models. The Llama interval and all zero-shot intervals include zero (\Cref{tab:ablations}(c)).

\begin{figure*}[!t]
\centering
\includegraphics[width=\textwidth]{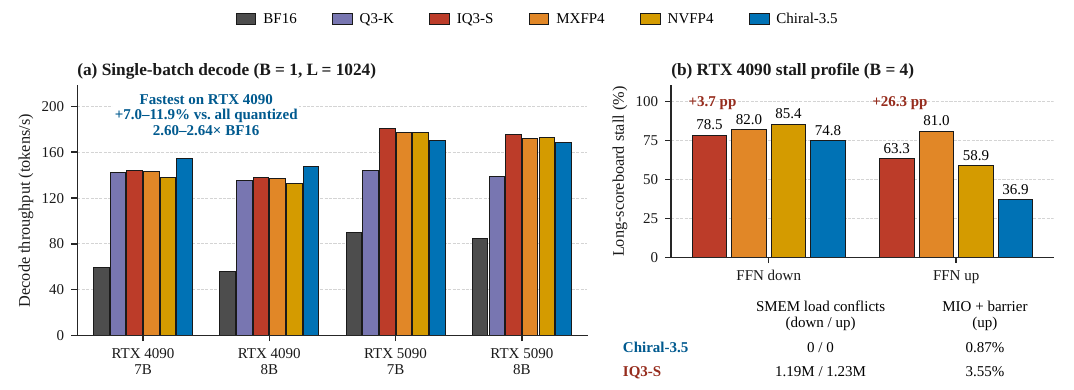}
\caption{GPU decoding with a \BF{} reference and five block-32 A8 quantized backends. (a)~Aggregate throughput for each of the six backends on both GPU generations at $B{=}1,L{=}1024$. (b)~Long-scoreboard stall percentages per active warp for the up and down projections on RTX~4090 for Qwen2.5-7B at $B{=}4$. Red labels give the \IQS{} minus \ChiralThree{} stall share in percentage points; differences use unrounded counters. The table below the bars reports shared-load conflicts per projection and the combined stall share for memory input/output throttling and barriers.}
\label{fig:crossgen}
\end{figure*}

\begin{table*}[!t]
\centering
\caption{\small 28~nm Single-Tile Pre-Layout PPA Comparison (32~MAC/Cycle, 6-Stage $N{+}5$ Pipeline, Gate-Level Power)}
\label{tab:28nm_ppa}
\footnotesize
\setlength{\tabcolsep}{3.8pt}
\begin{tabular*}{\textwidth}{@{\extracolsep{\fill}}lcrrrrrrrrrr@{}}
\toprule
 & & & \multicolumn{4}{c}{Area ($\mu\text{m}^2$)} & \multicolumn{3}{c}{TT Power (mW)} & \multicolumn{2}{c}{pJ/MAC} \\
\cmidrule(lr){4-7}\cmidrule(lr){8-10}\cmidrule(lr){11-12}
Format & \bpw & $W$ & Total & Decoder & Mul.\ \& Tree & Accum. & W25 & G25 & W85 & W25 & G25 \\
\midrule
\multicolumn{12}{@{}l}{\textit{(a) 500~MHz netlists (SSG setup slack 0.0000--0.0002~ns)}} \\
\textbf{\ChiralThree{}} & \textbf{3.50} & \textbf{6} & \textbf{8,535} & \textbf{748} & \textbf{4,496} & \textbf{3,291} & \textbf{8.71} & \textbf{8.93} & \textbf{8.99} & \textbf{0.545} & \textbf{0.558} \\
\IQS{} & 3.44 & 5 & 11,175 & 2,707 & 4,133 & 4,335 & 10.4 & 10.8 & 10.6 & 0.650 & 0.675 \\
\AMSSymI{} & 3.50 & 7 & 9,157 & 350 & 5,383 & 3,423 & 9.11 & 9.55 & 9.41 & 0.569 & 0.597 \\
\MXFP{} & 4.25 & 5 & 7,323 & 267 & 4,227 & 2,829 & 6.02 & 6.21 & 6.20 & 0.376 & 0.388 \\
\NVFP{} & 4.50 & 5 & 9,137 & 271 & 4,250 & 4,615 & 8.14 & 8.30 & 8.40 & 0.509 & 0.519 \\
\midrule
\multicolumn{12}{@{}l}{\textit{(b) 1,000~MHz netlists (SSG setup slack 0.0000--0.0001~ns)}} \\
\textbf{\ChiralThree{}} & \textbf{3.50} & \textbf{6} & \textbf{9,918} & \textbf{851} & \textbf{5,288} & \textbf{3,778} & \textbf{18.3} & \textbf{19.3} & \textbf{18.6} & \textbf{0.572} & \textbf{0.603} \\
\IQS{} & 3.44 & 5 & 12,808 & 3,178 & 4,379 & 5,250 & 20.1 & 21.5 & 20.5 & 0.628 & 0.672 \\
\AMSSymI{} & 3.50 & 7 & 10,108 & 396 & 5,793 & 3,919 & 16.6 & 17.8 & 16.9 & 0.519 & 0.556 \\
\MXFP{} & 4.25 & 5 & 7,754 & 272 & 4,167 & 3,315 & 12.1 & 12.7 & 12.4 & 0.378 & 0.397 \\
\NVFP{} & 4.50 & 5 & 9,781 & 273 & 4,210 & 5,298 & 15.6 & 15.9 & 15.9 & 0.488 & 0.497 \\
\midrule
\end{tabular*}
\begin{tabular*}{\textwidth}{@{\extracolsep{\fill}}lccccc@{}}
\multicolumn{6}{@{}l}{\textit{(c) Independent SSG period resynthesis (0.05~ns steps; separate netlists from (a) and (b))}} \\
Metric & \textbf{\ChiralThree{}} & \IQS{} & \AMSSymI{} & \MXFP{} & \NVFP{} \\
\midrule
Resynth.\ $F_{\max}$ (MHz) / Min.\ Period (ns) & \textbf{1,111.1 / 0.90} & 1,052.6 / 0.95 & 1,111.1 / 0.90 & 1,111.1 / 0.90 & 1,111.1 / 0.90 \\
Passing Netlist Area ($\mu\text{m}^2$) & \textbf{11,602} & 13,630 & 11,217 & 8,468 & 10,755 \\
\bottomrule
\end{tabular*}
\par\vspace{2pt}
\raggedright\footnotesize
In panels~(a)--(b), W and G denote Whisper (187 cycles) and Gaussian (123 cycles) switching traces, with temperature in $^\circ$C; W85 applies the 25$^\circ$C Whisper \acrshort{vcd} to the 85$^\circ$C power library. Mul.\ \& Tree excludes the accumulator, and total area includes top-level logic. Panel~(c) reports the best passing frequency and corresponding area from separate period resynthesis, not the slack-implied $F_{\max}$ of the 500 or 1,000~MHz netlists. Static pre-layout hold margins of $-0.0761$ to $-0.0423$~ns require buffering during clock-tree synthesis and placement; dynamic TT-\acrshort{sdf} simulations pass with zero violations.
\end{table*}

\begin{figure}[!t]
\centering
\includegraphics[width=\columnwidth]{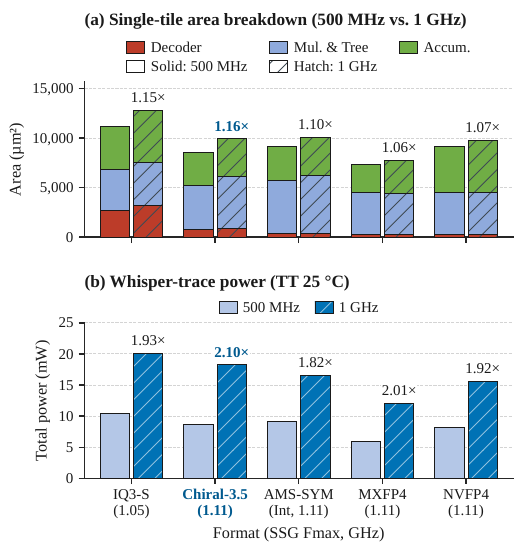}
\caption{28~nm scaling with identical lane retiming. Ratios compare 1~GHz with 500~MHz for (a)~total tile area, broken down by component, and (b)~Whisper power at TT 25$^\circ$C. Labels below (b) give resynthesized SSG setup limits in GHz.}
\label{fig:28nm_freq}
\end{figure}

\begin{figure*}[!t]
\centering
\includegraphics[width=\textwidth]{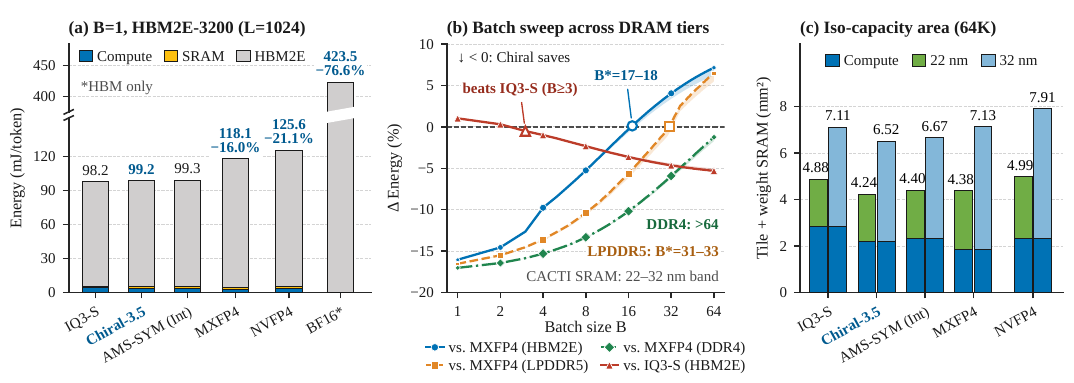}
\caption{Qwen2.5-7B on 256 tiles with seven projections and \BF{} \acrshort{kv} traffic, excluding the output head ($L{=}1024$, 500~MHz, TT 25$^\circ$C, Whisper, $\alpha{=}1$). (a)~Energy per token at $B{=}1$ includes 22~nm \acrshort{sram} for all five formats, while \BF{}$^*$ counts HBM2E energy alone. Negative percentages denote \ChiralThree{} savings relative to each baseline. (b)~$\Delta E(\%) = 100(E_{\mathrm{Chiral}} - E_{\mathrm{ref}})/E_{\mathrm{ref}}$ across batches with 22/32~nm \acrshort{sram}. (c)~Iso-capacity area of 256 tiles and 65,536 32-weight-equivalent blocks using CACTI~7 weight macros at 22 and 32~nm.}
\label{fig:system_ppa}
\end{figure*}

\textbf{Calibration transfer and data-free limits.}
Calibrating diagonal importance on 4,096 tokens from the C4 English validation split~\cite{raffel2020c4} preserves the sub-four-bit perplexity lead of \ChiralThree{} on both Qwen2.5-7B and Llama-3.1-8B (\Cref{tab:calib}(a)). Paired differences from fixed \MXFP{} (\Cref{tab:llm_accuracy}) are \MetricTransferSevenMXFPDiff{} and \MetricTransferEightMXFPDiff{}, while differences from \NVFP{} are \MetricTransferSevenNVFPDiff{} and \MetricTransferEightNVFPDiff{}.

On Llama-3.1-8B, removing importance weighting raises \ChiralThree{} perplexity from \MetricPPLEightChiral{} to \MetricFreeEightChiralThreePPL{} and lowers mean zero-shot accuracy from \MetricZSEightChiral{}\% to \MetricFreeEightChiralThreeMean{}\%, placing it behind both RTN baselines on both metrics (\Cref{tab:calib}(b)). With WikiText-2 calibration, \ChiralThree{} outperforms \MXFP{} on both metrics. Its perplexity remains higher than \NVFP{} (\MetricPPLEightChiral{} vs.\ \MetricPPLEightNVFP{}), while the paired zero-shot difference is $+0.65$~\gls{pp} (95\% \gls{ci} $[-0.13,+1.44]$). Across both models, uncalibrated \ChiralThree{} achieves the lowest perplexity among all tested uncalibrated sub-four-bit formats. Without an importance matrix, \IQS{} reaches \MetricFreeEightIQSPPL{} perplexity on Llama-3.1-8B.

\subsection{End-to-End GPU Decoding}
\label{sec:eval_gpu}

At $B{=}1$, the lower copy bandwidth of RTX~4090 favors compact blocks (\Cref{tab:gpu_e2e,fig:crossgen}). \ChiralThree{} ranks first on both models, leading the other four A8 quantized backends by \MetricAdaLead{}\% (7.0--7.8\% ahead of \IQS{} and up to 11.9\% ahead of \NVFP{}). At $B{=}4$, it stays within 1\% of \IQS{} and \MXFP{} and leads \NVFP{} by \MetricAdaFour{}\%. At $B{=}8$, it outpaces \IQS{} by \MetricAdaEightIQ{}\% and \QThreeK{} by \MetricAdaEightQ{}\%.

On RTX~5090, higher bandwidth exposes scalar unpacking. At $B{=}1$, \ChiralThree{} beats \QThreeK{} by 18--21\% and trails the split-plane kernels and \IQS{} by \MetricBlackLag{}\%, with the largest deficit against \IQS{} on Qwen2.5-7B at $L{=}1024$. At $B{=}4$, reusing decoded weights brings throughput close to the four-bit kernels and ahead of \IQS{} by \MetricBlackLead{}\% and \QThreeK{} by 23.6--25.4\%. The packed weights save \MetricGpuVramSaveLow{}--\MetricGpuVramSaveHigh{}~GiB over the four-bit formats.

\textbf{Batch scheduling.}
At $B{=}8$ on RTX~5090, throughput from the median step latency pooled across three runs for the generic batched \ChiralThree{} kernel reaches \MetricGenericTps{}~tok/s on Qwen2.5-7B and Llama-3.1-8B, respectively. Six of the 12 $B{=}8$ configurations varied by $>0.4$~ms across runs, including one higher-latency Llama \ChiralThree{} run at 14.173~ms versus 13.748~ms pooled over all steps of the three runs. In isolated FFN down projections, replacing the generic batched kernel with a batch-specialized ($B{=}8$) schedule accelerates \ChiralThree{} by \MetricFixedAda{}$\times$ on Ada and \MetricFixedBlack{}$\times$ on Blackwell. With both formats on the fixed schedule, \ChiralThree{} leads \IQS{} by \MetricFixedLead{}\%.

\textbf{Memory dependencies.}
The up projection shows the largest long-scoreboard gap (\Cref{fig:crossgen}(b)). Eliminating bank conflicts alone saves little time in the broadcast control (\Cref{sec:gpu_limits}), whereas register lookup removes both the shared load and its synchronization.

\textbf{Native software reference.}
Native \texttt{llama.cpp} uses a quantized output head and FP16 \gls{kv} cache. Our six backends share a \BF{} output head (1.09~GB per Qwen-7B step) and \BF{} \gls{kv} cache to isolate projection formats. On the same RTX~5090, \texttt{llama-bench} on Qwen2.5-7B reaches \MetricNativeIQ{}~tok/s for \IQS{} and \MetricNativeQ{}~tok/s for the mixed \QThreeK{} preset at prefixes of 128 and 1024 tokens.

\subsection{Commercial 28~nm Single-Tile PPA and Frequency Scaling}
\label{sec:eval_ppa}

Hardwired mirrored-coset decoding eliminates the lookup-table area penalty of \IQS{} at 32~\glspl{mac}/cycle (\Cref{tab:28nm_ppa,fig:28nm_freq}). At 500~MHz, \ChiralThree{} ($W{=}6$, peak 31) cuts decoder area by \MetricDecSaveVsIQS{}\% and tile area by \MetricAreaFiveSaveVsIQS{}\% versus \IQS{}, while lowering power by \MetricPwrFiveSaveVsIQS{}\% on Whisper and \MetricPwrGaussianFiveSaveVsIQS{}\% on Gaussian. Relative to \AMSSymI{} ($W{=}7$, peak 44), area and Whisper power fall by 6.8\% and 4.4\%, reflecting both codebook structure and operand width. Against \NVFP{}, the tile saves 6.6\% area and 22.2\% weight traffic at an extra 0.036~pJ/MAC on Whisper.

At 1~GHz the area and power advantages over \IQS{} persist (\MetricAreaOneGSaveVsIQS{}\% less area, \MetricPwrOneGSaveVsIQS{}\% and \MetricPwrGaussianOneGSaveVsIQS{}\% lower Whisper and Gaussian power). Resynthesis in 0.05~ns steps gives a 5.6\% higher SSG setup limit for all four alternatives to \IQS{}.

At 1~GHz, \ChiralThree{} draws more Whisper power than \AMSSymI{}, reversing their 500~MHz ranking. Dynamic power exceeds 99.8\% of the total, and \ChiralThree{} glitch power is lower (230.8~$\mu$W versus 246.6 for \AMSSymI{} and 310.4 for \IQS{}).

The Stage-1 path combines lookup, reflection and $6{\times}8$ multiplication, so meeting the tighter timing target requires aggressive upsizing. Mul.\ \& Tree area grows 17.6\%, versus 7.6\% for \AMSSymI{} and 6.0\% for \IQS{}. Mul.\ \& Tree power scales by $2.05\times$ versus $1.67\times$ for \AMSSymI{}, while decoder and accumulator power grow $2.04\times$ and $2.19\times$. Of the 1.7~mW excess over \AMSSymI{}, 0.93~mW comes from Mul.\ \& Tree and 0.62~mW from the decoder.

\subsection{NPU Energy and Area Across Batch Sizes}
\label{sec:eval_system}

\textbf{Single-Stream Decoding ($B{=}1$).}
Off-chip traffic reverses the single-tile energy ranking (\Cref{fig:system_ppa}(a)). At the default operating point, HBM2E accounts for \MetricSysEngChiralDram{} of \MetricSysEngChiralLow{}--\MetricSysEngChiralHigh{}~mJ/token (\MetricSysEngChiralDramDyn{}~mJ dynamic and \MetricSysEngChiralDramBg{}~mJ background), while tile compute (\MetricSysEngChiralComp{}~mJ), 22/32~nm \gls{sram} (\MetricSysEngChiralSramLow{}--\MetricSysEngChiralSramHigh{}~mJ), leakage (\MetricSysEngChiralLeak{}~mJ), and shared operators (\MetricSysEngChiralOther{}~mJ) make up the remainder. Energy per token for \ChiralThree{} stays within 1.1\% of the other sub-four-bit formats.

\ChiralThree{} raises throughput from \MetricSysTpsHbmMXFP{} (\MXFP{}) and \MetricSysTpsHbmNVFP{} (\NVFP{}) to \MetricSysTpsHbm{}~tok/s. This cuts the \gls{edp} (\MetricSysEdpChiralLow{}--\MetricSysEdpChiralHigh{}~$\text{mJ}\cdot\text{ms}$) by \MetricSysEdpSaveMXFPPct{}\% and \MetricSysEdpSaveNVFPPct{}\%, respectively.

On LPDDR5-6400, \ChiralThree{} reaches \MetricSysTpsLpddr{}~tok/s and saves 16.5--16.6\% energy versus \MXFP{} and 21.4\% versus \NVFP{}. On DDR4-3200 (\MetricSysTpsDdr{}~tok/s), savings rise to 17.0\% and 21.7\%, respectively. Comparable savings (15.2--15.9\% vs.\ \MXFP{}, 20.1--20.9\% vs.\ \NVFP{}) hold on Qwen2.5-14B (\MetricSysTpsFourteenHbm{}~tok/s on HBM2E), Llama-3.1-8B, $L{=}4096$, Gaussian activity, and 85$^\circ$C.

\textbf{Output-head sensitivity.}
Adding a serial \BF{} output-head read reduces throughput and narrows the energy advantage over both four-bit formats (\Cref{tab:output_head}). At $B{=}1,L{=}1024$ with HBM2E and 22~nm SRAM, we add one serial \BF{} output-head read per step for every format, using simulated \BF{} bandwidth. We charge DRAM read energy plus background and refresh energy and tile and SRAM leakage during the transfer, assuming no additional compute delay and omitting head compute dynamic energy. Arrows in \Cref{tab:output_head} show the change from the seven-projection and \gls{kv} baseline to the same model with the output-head read.

\begin{table}[!t]
\centering
\caption{\small Output-Head Read Sensitivity on the 256-Tile NPU ($B{=}1, L{=}1024$, HBM2E, 22~nm SRAM)}
\label{tab:output_head}
\footnotesize
\setlength{\tabcolsep}{2.3pt}
\begin{tabular*}{\columnwidth}{@{\extracolsep{\fill}}lcccc@{}}
\toprule
& Read & \ChiralThree{} & \multicolumn{2}{c}{Energy saved (\%) vs.}\\
Model & (GB) & (tok/s) & \MXFP{} & \NVFP{}\\
\midrule
Qwen-7B & 1.09 & $229.1\to166.7$ & $16.0\to12.3$ & $21.1\to16.4$\\
Llama-8B & 1.05 & $209.4\to157.5$ & $15.7\to12.4$ & $20.7\to16.6$\\
Qwen-14B & 1.56 & $111.6\to88.5$ & $15.8\to13.1$ & $20.8\to17.4$\\
\bottomrule
\end{tabular*}
\end{table}

\textbf{Batch Crossovers.}
Larger $B$ amortizes weight reads by $1/B$ (\Cref{fig:system_ppa}(b)). Across six $\alpha{\times}\text{SRAM}$ combinations at 500~MHz, the \MXFP{} energy crossover spans $B^*{=}$\MetricSysBStarMXFPHbmSens{} on HBM2E and \MetricSysBStarMXFPLpddrSens{} on LPDDR5. On DDR4, the crossover occurs only at $\alpha{=}1.4$ (\MetricSysBStarMXFPDdrSens{}).

At the default $\alpha{=}1$, \ChiralThree{} becomes more energy efficient than \IQS{} at $B{=}$\MetricSysBStarIQSLpddr{} on LPDDR5 and \MetricSysBStarIQSDdr{} on DDR4. Its energy stays below \NVFP{} and \AMSSymI{} across $B \le 64$ on all tiers.

\textbf{Area and Clock Frequency.}
At equal capacity (65,536 32-weight-equivalent blocks, accounting for the native 256-weight superblocks of \IQS{}), CACTI~7 weight macros occupy 0.281 and 0.590~$\mu\text{m}^2$/bit at 22 and 32~nm, respectively. At 500~MHz these densities give \ChiralThree{} the smallest combined area (\Cref{fig:system_ppa}(c)).

Under an \emph{iso-area} budget (256 \ChiralThree{} tiles plus 1.5~MiB \gls{sram}, 5.09/8.29~$\text{mm}^2$ at 22/32~nm, allocated in 8-tile groups), the same area fits \MetricSysIsoTilesIQS{} \IQS{}, \MetricSysIsoTilesNVFP{} \NVFP{} or \AMSSymI{}, or \MetricSysIsoTilesMXFP{} \MXFP{} tiles. On HBM2E, the larger \MXFP{} array overtakes \ChiralThree{} in throughput at $B{=}4$ and in energy efficiency at $B{=}11$. At $B{=}64$, \MXFP{} reaches 725.8~tok/s at 10.15--10.77~mJ/token. At the same batch size, \ChiralThree{} exceeds \IQS{} throughput by 33.3\% (\MetricSysTpsBSixtyFourFive{} vs.\ 470.8~tok/s) and uses 15.8\% less energy.

Raising the clock to 1~GHz increases $B{=}1$ \gls{edp} by \MetricSysOneGEdpPenalty{}\%. With 22~nm weight SRAM, iso-capacity area grows by 8.3\% to \MetricSysAreaOneG{}~$\text{mm}^2$. At $B{=}64$, the higher clock cuts \gls{edp} by \MetricSysOneGBSixtyFourEdpSaveLow{}--\MetricSysOneGBSixtyFourEdpSaveHigh{}\%, doubling throughput (\MetricSysTpsBSixtyFourFive{} to \MetricSysTpsBSixtyFourOneG{}~tok/s) and lowering total energy from 11.53--12.15 to 9.43--9.87~mJ/token. At 1~GHz on HBM2E, \MXFP{} and \NVFP{} use less energy than \ChiralThree{} starting at $B^*{=}$\MetricSysBStarMXFPOneGHbm{} and $B^*{=}$\MetricSysBStarNVFPOneGHbm{}, respectively.

\section{Related Work, Discussion, and Conclusion}
\label{sec:conclusion}

\subsection{Related Work}
\label{sec:related}

\textbf{Microscaling and Scalar Formats.}
Posit~\cite{gustafson2017posit} varies precision within a scalar, whereas VS-Quant~\cite{dai2021vsquant}, OCP \MXFP{}~\cite{rouhani2023microscaling,ocp2023mx} and NVIDIA \NVFP{}~\cite{nvidia2025nvfp4} share scales across elements. \ChiralThree{} also uses the scale to select a reconstruction grid.

\textbf{Sub-4-Bit Quantization and Post-Training Transforms.}
Post-training methods can change the weights, the reconstruction grid or the basis in which quantization operates. GPTQ~\cite{frantar2023gptq} uses second-order weight updates for \gls{ptq}, while AWQ~\cite{lin2024awq} and SmoothQuant~\cite{xiao2023smoothquant} apply activation-aware channel scaling. LLM.int8()~\cite{dettmers2022llmint8} uses outlier-aware mixed-precision decomposition. QuIP\#~\cite{tseng2024quipsharp} and \IQS{}~\cite{gerganov2023llamacpp} use lattice codebooks, QTIP~\cite{tseng2024qtip} uses trellis coding, and AQLM~\cite{egiazarian2024aqlm} uses additive codebooks. \QThreeK{}~\cite{gerganov2023llamacpp} implements multi-plane scalar block quantization. QuaRot~\cite{ashkboos2024quarot} and SpinQuant~\cite{liu2025spinquant} rotate the quantization basis. We evaluate six quantized formats and \BF{} with and without online $\Hrot$ rotation to separate basis rotation from grid choice (\Cref{sec:eval_ablations}).

\textbf{Low-Bit LLM Hardware Accelerators and GPU Kernels.}
Hardware accelerators such as ANT~\cite{guo2022ant}, OliVe~\cite{guo2023olive}, and BitMoD~\cite{chen2025bitmod} explore adaptive non-uniform types and outlier side-paths. On GPUs, SqueezeLLM~\cite{kim2024squeezellm} applies dense-and-sparse sensitivity-based quantization, while Marlin~\cite{frantar2025marlin} and QServe~\cite{lin2025qserve} optimize 4-bit or W4A8 unpacking. \ChiralThree{} combines a fixed 2-byte header with heavy-tail grid selection in a uniform 3.50-\bpw{} block. This layout supports both register-resident \gls{gpu} execution and hardwired field extraction in a 28~nm tile.

\subsection{Discussion and Engineering Scope}
\label{sec:discussion}

Which format wins depends on platform bandwidth, batch size, and calibration. On GPUs, our comparison fixes block-32 A8 precision across five \gls{simt} kernels and does not evaluate native FP4 Tensor Cores or mixed-precision engines; without 4,096-token calibration, \ChiralThree{} loses its Llama-3.1-8B perplexity lead over \MXFP{}. On dedicated hardware, the five equal-throughput tiles are evaluated in pre-layout 28~nm synthesis prior to routing parasitics and hold-violation buffering. The 256-tile system model brackets 28~nm \gls{sram} with 22/32~nm macros, uses proxy \gls{dram} currents and interface loads, excludes on-chip network, memory-controller, and \gls{dram} PHY costs, and models the \BF{} output head as a bandwidth sensitivity term.

\subsection{Conclusion}
\label{sec:final_conclusion}

Reflection and scale-residue switching fit four regular and four exact-zero heavy-tail grids into eight 32-bit table words. With 4,096-token diagonal importance weighting, one fixed \MetricChiralTableBytes{}-byte table achieves lower WikiText-2 perplexity than \MXFP{}, \IQS{}, \QThreeK{}, and \AMSSymE{} across \mbox{1.5B--14B} models (and below \AMSSymI{} on 7B--14B). Across the shared A8 \gls{gpu} runtime at batch one, \ChiralThree{} leads all quantized baselines on RTX~4090 (\MetricAdaSpeed{}$\times$ \BF{} cuBLAS with \BF{} activations). On RTX~5090, it trails \IQS{} and the split-plane four-bit kernels at batch one and overtakes \IQS{} by \MetricBlackLead{}\% at batch four in the high-latency regime. In 28~nm pre-layout synthesis at 500~MHz, hardwired decoding reduces tile area by \MetricAreaFiveSaveVsIQS{}\% and Whisper-trace power by \MetricPwrFiveSaveVsIQS{}\% relative to \IQS{}. In the 256-tile HBM2E system model, \ChiralThree{} lowers single-stream energy by \MetricSysSaveMXFPPct{}\% and \MetricSysSaveNVFPPct{}\% relative to \MXFP{} and \NVFP{}, with \MXFP{} overtaking \ChiralThree{} in energy efficiency starting at batch sizes of \MetricSysBStarMXFPHbm{}.

\bibliographystyle{IEEEtran}
\IEEEtriggeratref{27}
\bibliography{references}

\end{document}